# Redefining Sequencing Data Representation Enables Efficient Storage and Scalable Computational Omics

**Adrian Tkachenko[1,2], Sepehr Salem[1,2], Zulal Bingol[3], Mohammed Nayeem Uddin[1,2], Ayotomiwa Ezekiel Adeniyi[2], Akshat Prasanna[1], Alexander Zelikovsky[2], Gagandeep Singh[4], Serghei Mangul[5,6,7], Can Alkan[3], Mohammed Alser[1,2]**

[1]ALSER Lab, Computational Life Sciences, Georgia State University, Atlanta, GA 30303, USA

[2]Department of Computer Science, Georgia State University, Atlanta, GA 30303, USA

[3]Department of Computer Engineering, Bilkent University, Ankara 06800, Turkey

[4]Research and Advanced Development, AMD, Switzerland

[5]Małopolska Centre of Biotechnology, Jagiellonian University, Kraków, Poland

[6]Biological and Life Sciences Division, Mohamed bin Zayed University of Artificial Intelligence, Abu Dhabi, Masdar City, United Arab Emirates

[7]Department of Computers, Informatics and Microelectronics, Technical University of Moldova, Chișinău, Moldova

# Abstract:

Genome sequencing produces bases and quality scores as inseparable observations, yet all dominant sequencing data formats including FASTQ, SAM, and BAM, along with every compression tool, store them as independent fields. This decoupling creates pervasive bottlenecks in storage, transfer, analysis, and cloud cost. We introduce FASTR, a lossless representation that couples each nucleotide with its quality score into a single numeric value through a compact encoding that adapts to the quality score alphabet of each sequencing platform. FASTR reduces file size by up to 4.42x without compression, is format- and compression-agnostic, and integrates with existing tools such as minimap2 with no computational overhead. Across eight widely used compression tools and genomic formats, FASTR improves compression speed by up to 10x and cuts full round-trip processing time by up to 3.33x. FASTR reduces cloud costs by up to 35% and provides the representational foundation for scalable computational omics.

# 1. Introduction

Genome sequencing has become a cornerstone of modern biology and biomedical discoveries. Hundreds of terabytes of sequencing data are generated and exchanged daily, costing institutions millions of dollars in storage and data transfer[1]. Hundreds of petabytes more reside in public repositories such as NCBI SRA and EMBL-EBI ENA, with that figure growing rapidly[2–4]. Yet the formats used to represent this data have remained unchanged since the late 1990s, despite profound advances in sequencing throughput, accuracy, cost, and portability[5,6]. Every base call produced by a sequencer is intrinsically coupled to a confidence estimate, called a base quality score. In Illumina sequencing, both the base call and quality score are derived from the same fluorescence intensity signal[7] (Figure 1a). In Oxford Nanopore sequencing, both are jointly decoded from the same ionic current trace by a recurrent neural network basecaller[8]. In PacBio HiFi, both emerge from the same circular consensus sequencing process[9]. The base and its quality score are a single, inseparable observation, yet the dominant formats for storing quality-aware sequencing data, including FASTQ[5], SAM[10], BAM[10], uBAM[10], and CRAM[11], artificially separate them into decoupled fields. This representational mismatch between how sequencing data is generated and how it is stored has accumulated into a pervasive infrastructure bottleneck, increasing storage size, execution time, and cost to store, transfer, and process sequencing data at scale.

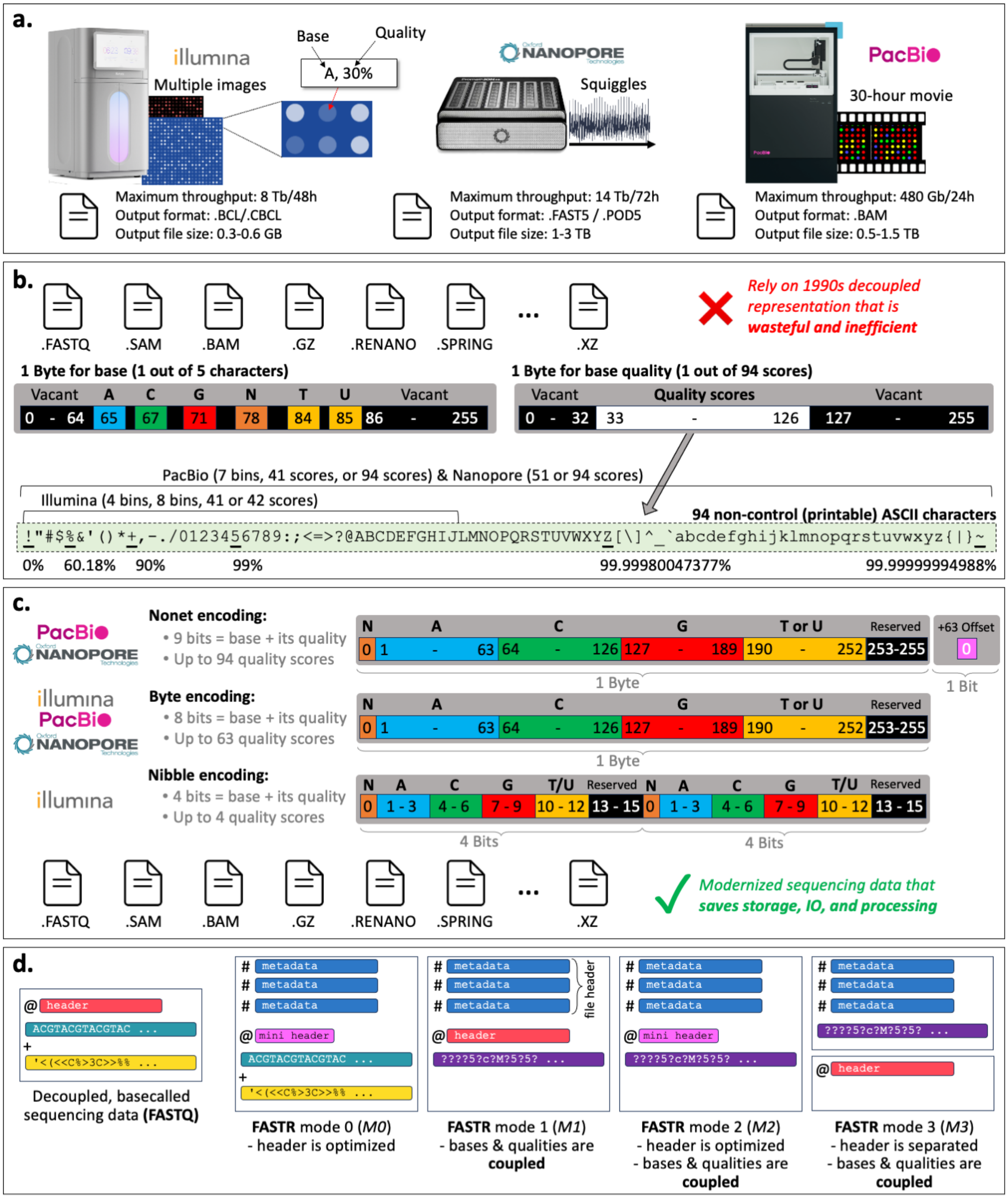

**Figure 1. Genomic bases and their quality scores are coupled during sequencing but artificially**

**decoupled in all existing storage formats, and FASTR restores this coupling through implicit partitioned range encodings. (a)** The three prominent sequencing technologies produce bases and their associated quality scores as inseparable observations during sequencing. **(b)** Yet sequencing data is basecalled and stored as decoupled data in FASTQ format, a representation that has remained unchanged since its introduction and that all downstream formats inherit. The quality score alphabet varies by technology. **(c)** FASTR losslessly restores base-quality coupling through three implicit partitioned range encodings, nibble, byte, and nonet. **(d)** FASTR provides four processing modes, M0, M1, M2, and M3, differing in how read headers are handled alongside the coupled base-quality data.

Treating bases and quality scores as independent streams, despite their intrinsic biological and computational dependence, obscures their joint statistical structure and reduces the accuracy of downstream interpretation. A base call is only meaningful in the context of its confidence, and ignoring this coupling propagates errors into variant calling, genome assembly, and error correction[12]. This is experimentally demonstrated by read mappers that explicitly couple base identity with quality score during alignment and consistently outperform tools that treat the two independently[13]. For example, Stampy[14] uses a probabilistic alignment model that directly weights base identities by their quality scores, and NovoAlign[15] performs quality-aware alignment using posterior alignment probability. Both approaches achieve higher accuracy and sensitivity than tools that treat bases and quality scores as separate streams.

Beyond interpretation accuracy, the same decoupled representation creates a second and equally damaging problem that fundamentally degrades the efficiency of compression and storage tools in the sequencing data ecosystem. Current attempts to address the storage burden of sequencing data remain inadequate, because they treat symptoms rather than the root cause. Most existing efforts follow the industry standard of using gzip[16], or its multithreaded variant pigz[17], to compress sequencing data as both support streaming compression and decompression, allowing data to be processed incrementally without requiring the entire dataset to be available upfront. However, as general purpose compressors operating on heterogeneous stream of nucleotide sequences, quality scores, read identifiers, and delimiters, they provide modest compression gains and introduce substantial parsing overhead (parsing gzipped FASTQ is ~10x slower than parsing plain FASTQ[18]). Other general-purpose compressors such as XZ[19], libbsc[20], and OpenZL[21] achieve higher compression ratios by exploiting data redundancy through advanced coding techniques or multiple compression algorithms, but require decompression before downstream analysis, preventing streaming workflows. Another approach, known as reference-based compression and used in SAM[10], BAM[10], CRAM[11], and ReNANO[22], replaces each read with its alignment to a known reference sequence, storing only its genomic position and sequence differences. Although this substantially reduces storage requirements, it increases compression and decompression times by 2–3 orders of magnitude and requires a reference sequence, rendering it less suitable for metagenomic samples, novel organisms, or uncharacterized datasets. Specialized sequence-aware compressors including SPRING[23], FQSqueezer[24], and CoLoRd[25] exploit inter-read redundancy through read sorting, subsequence matching, or overlap graphs, achieving higher compression ratios, but at the cost of substantially slower compression and mandatory full decompression before use. Lossy approaches[25–27] including quality-score quantization, binning, and omission reduce file size irreversibly, with effects on downstream analyses that remain difficult to predict. Standardization and proprietary efforts such as MPEG-G (ISO/IEC 23092-2:2024)[28] and Genozip[29] have struggled to gain broad adoption due to high computational complexity, limited compatibility with existing omics tools, and restrictive licensing. Beyond compression, tools that adopt the decoupled representation must read twice the necessary data, parse two separate streams, and write them back independently, increasing I/O costs and intermediate storage requirements.

We introduce ***FASTR***, a lossless framework that couples bases with their quality scores in an instrument-native representation, reducing the size of sequencing data, improving its compression ratio, and making it faster to read, write, parse, and compress. We propose a novel implicit partitioned range encoding scheme that divides the encoding space into contiguous non-overlapping intervals, one per nucleotide base, and stores the quality score as an offset from the interval's lower bound. This couples each base with its quality score into a single numeric value without explicitly storing the base identity and more efficiently than naive coupling implementations. We define three technology-aware encoding granularities that together span all existing sequencing platforms, with each granularity optimally matched to a distinct class of instruments based on their quality score alphabet. We show that base-quality coupling is format- and compression-agnostic and beneficial to widely used sequencing formats and compressors including FASTQ, SAM, BAM, gzip, XZ, SPRING, SPRING-BSC, RENANO, and Genozip. This constitutes the first systematic co-design of a sequencing data representation and its downstream tools, spanning raw storage and data transfer through compression, decompression, parsing, and downstream analysis. We also update klib[30], a widely used library in omics tools, to natively accept the coupled representation, enabling many established workflows (as we experimentally evaluated minimap2[31]) to be immediately compatible without modification. We introduce a context-aware metadata representation that records provenance information once in a structured global file header, eliminating redundant repetition across millions of read records. This contribution is frequently overlooked yet has broad impact as it solves both redundancy overhead in sequencing data formats (we observe that 10-20% of Illumina FASTQ is redundant header information) and omission of sequencing metadata in SAM, BAM, and CRAM. Together, these three contributions reduce file size without any loss of information and consistently improve the compression ratio and speed of every downstream compressor evaluated, across Illumina, PacBio, and Oxford Nanopore datasets. FASTR represents sequencing data as compact numeric values, making it natively consumable by machine learning pipelines and establishing the foundation for AI-ready, efficient, and scalable computational omics.

## 2. Results

Before introducing FASTR, we first establish why simpler coupling approaches fail to provide meaningful storage or computational benefits, motivating the need for our approach. The standard two-byte representation (one byte per base and one byte per quality score) used in all existing sequencing data formats is deeply wasteful. One byte encodes just five possible bases, namely N, A, C, G, and T in DNA or U in RNA, leaving 251 of the 256 possible byte values unused. A second byte encodes quality scores that occupy at most 94 of 256 possible values, leaving the vast majority of the allocated bit space vacant (Figure 1b). A naive coupling of bases and quality scores would either interleave their two bytes in alternating order or pack 3 bits for the base and 7 bits for the quality score into 10 bits. The first approach (naive-raw) changes the structure of the byte stream but preserves the same per-byte value range, yielding no meaningful reduction in file size. The second approach (naive-packed) produces a continuous bitstream of 10-bit units that cross byte boundaries. Since the resulting byte values in the naive-packed can coincide with ASCII control characters such as newline characters, the read length must be recorded in each read header to correctly delimit reads. Neither approach exploits the statistical structure of the joint base-quality distribution, and as we demonstrate below, neither yields meaningful improvements in file size or compression efficiency.

FASTR addresses this fundamental inefficiency by exploiting the wide variability in the range of quality scores across sequencing technologies. Oxford Nanopore data spans either 51 or 94 distinct quality score values. Illumina data, including both pre-2009 and recent instruments, uses up to 41 or 42 distinct quality score values[32]. Some Illumina instruments running Real-Time Analysis (RTA) software bin quality scores into as few as 4 or 8 discrete values[33,34]. PacBio CLR and HiFi data also use up to 41 or 94 quality scores. New PacBio Revio instruments provide only 7 quality bins[35]. To exploit this variability, FASTR defines three technology-aware encoding granularities: nibble (4 bits), byte (8 bits), and nonet (9 bits) per coupled base-quality value. The nibble encoding partitions the 4-bit integer space into five contiguous non-overlapping intervals, one per nucleotide, assigned to N, A, C, G, and T (or U). N occupies value 0, A occupies 1 to 3, C occupies 4 to 6, G occupies 7 to 9, and T or U occupies 10 to 12, with values 13 to 15 reserved for FASTR operations (Figure 1c). Within each interval the quality score is stored as an offset from the interval's lower bound, making base identity and quality score recoverable by a single value lookup. The nibble encoding supports up to 4 distinct quality score bins, 3 of which support A, C, G, T, and U, and one independent bin for N bases, making it suitable for Illumina RTA data[33,34]. FASTR natively supports encoding DNA and RNA sequencing data from all platforms.

The byte encoding extends this partitioning to the 8-bit integer space, expanding each interval to accommodate up to 62 quality scores for A, C, G, T, and U, and an additional quality score for N. The values 253 to 255 are reserved for FASTR operations. This byte encoding supports the full range of standard Illumina and PacBio HiFi data. The nonet encoding extends the byte encoding with a secondary bit plane that flags positions whose quality exceeds 62 and adds a fixed offset of 63 to recover the full 94 values of the Phred94 alphabet required by Oxford Nanopore and PacBio data. All three granularities assign N a single representative quality score following the convention of all major sequencing platforms, which already report a fixed quality value for ambiguous base calls. Each granularity reserves three values at the top of its encoding space: 255 replaces the newline character, 254 replaces the @ character, and 253 serves as the in-record plane separator in nonet encoding. This removes a longstanding source of fragility in binary sequence formats and eliminates the need to record read length explicitly in each read header. FASTR automatically chooses the most appropriate granularity to ensure lossless reconstruction across all major sequencing platforms.

Beyond the read body, FASTR introduces a structured global file header that records experimental metadata including instrument identifier, run date, flow cell, and quality alphabet once for the entire file, eliminating the redundant repetition of this information across millions of individual read headers. FASTR further compacts individual read headers by separating the static template content shared across all reads from the small per-read variable fields, storing the template once and retaining only the variable identifiers per read. For a dataset of 50 million reads where each header repeats the same instrument identifier, run date, and flow cell information, FASTR stores this static content exactly once rather than 50 million times, substantially reducing the storage footprint of read headers. FASTR provides four coupling modes M0, M1, M2, and M3 that differ only in how bases, quality scores, and headers are handled (Figure 1d). M0 optimizes headers and leaves the bases and quality scores decoupled, isolating the contribution of header optimization from base-quality coupling. M1 keeps original headers and couples bases with their quality scores. M2 optimizes headers and couples bases with their quality scores. M3 writes headers to a separate file and couples bases with their quality scores. Each mode is tailored to meet distinct requirements for storage efficiency, parsing performance, and information retention. The selected mode, granularity, band boundaries, and quality mapping are all recorded in the file header, so the decoder reconstructs the input with no user-supplied flags.

We evaluate FASTR across 11 datasets totaling approximately 1.5 terabytes of sequencing data, spanning the three major sequencing technologies in use today (Supplementary Table 1). All experiments were run on an AMD HPC cluster[1,2], which features a 2.5 GHz AMD EPYC™ 7V13 64-core CPU and 64 GB of RAM. We use 16 CPU threads for all tools whenever applicable. Three datasets represent Illumina short-read sequencing, ranging from 1.1 GB to 17.3 GB. Five datasets represent PacBio HiFi long-read sequencing, ranging from 6.0 GB to 471.3 GB. Three datasets represent Oxford Nanopore long-read sequencing, ranging from 8.0 GB to 301.7 GB. This diversity of technologies, organisms, read lengths, coverage depths, and file sizes allows us to evaluate FASTR under realistic and varied conditions, from small targeted sequencing runs to whole-genome datasets exceeding 470 GB. To highlight the benefits of each FASTR encoding on a specific range of quality scores, we refer to datasets with up to 4 distinct quality score values as ⍰, datasets with up to 63 as ■, and datasets with up to 94 as ◆. We benchmark FASTR against two naive coupling implementations, four FASTR conversion modes, two state-of-the-art file formats, SAM and BAM, and six state-of-the-art compression tools, gzip, pigz, XZ, SPRING, ReNANO, and Genozip (Supplementary Table 2), evaluating wall clock time, peak memory usage, output file size, compression ratio, and compression and decompression speed across all datasets. All experiments were conducted on the same hardware to ensure fair comparison.

[1] AMD, the AMD Arrow logo, EPYC, and combinations thereof are trademarks of Advanced Micro Devices, Inc. Other product names used in this publication are for identification purposes only and may be trademarks of their respective companies.

[2] Results measured on internal AMD systems as of September 2026. Performance varies by system configuration.

## Naive coupling approaches fail to provide meaningful storage or computational benefits

We evaluated the four coupling modes of FASTR against two naive coupling approaches, naive-raw and naive-packed, across the 11 datasets. We applied pigz at compression level 9 using 16 threads to each coupling variant and to plain FASTQ, measuring wall-clock time and output file size for compression and decompression independently. Round-trip time includes coupling, compression, decompression, and decoupling, compared against the direct FASTQ gzip and gunzip cycle. Raw experimental results are reported in Supplementary Tables 3–9. Naive-raw coupling provides no meaningful storage benefit, producing files of nearly (0.92–1.08x) identical size to FASTQ (Figure 2a). The marginal size reduction observed in some datasets arises almost entirely from removal of the redundant third line of each FASTQ record rather than from any structural reorganisation of the sequence data. Consequently, naive-raw imposes a round-trip execution time slowdown of 1.2–7.2x (2x on average) on the eight datasets where its gzipping is slower than gzipping FASTQ (Figure 2d). This confirms that byte-level interleaving without structural encoding provides no computational benefit and actively harms pipeline throughput.

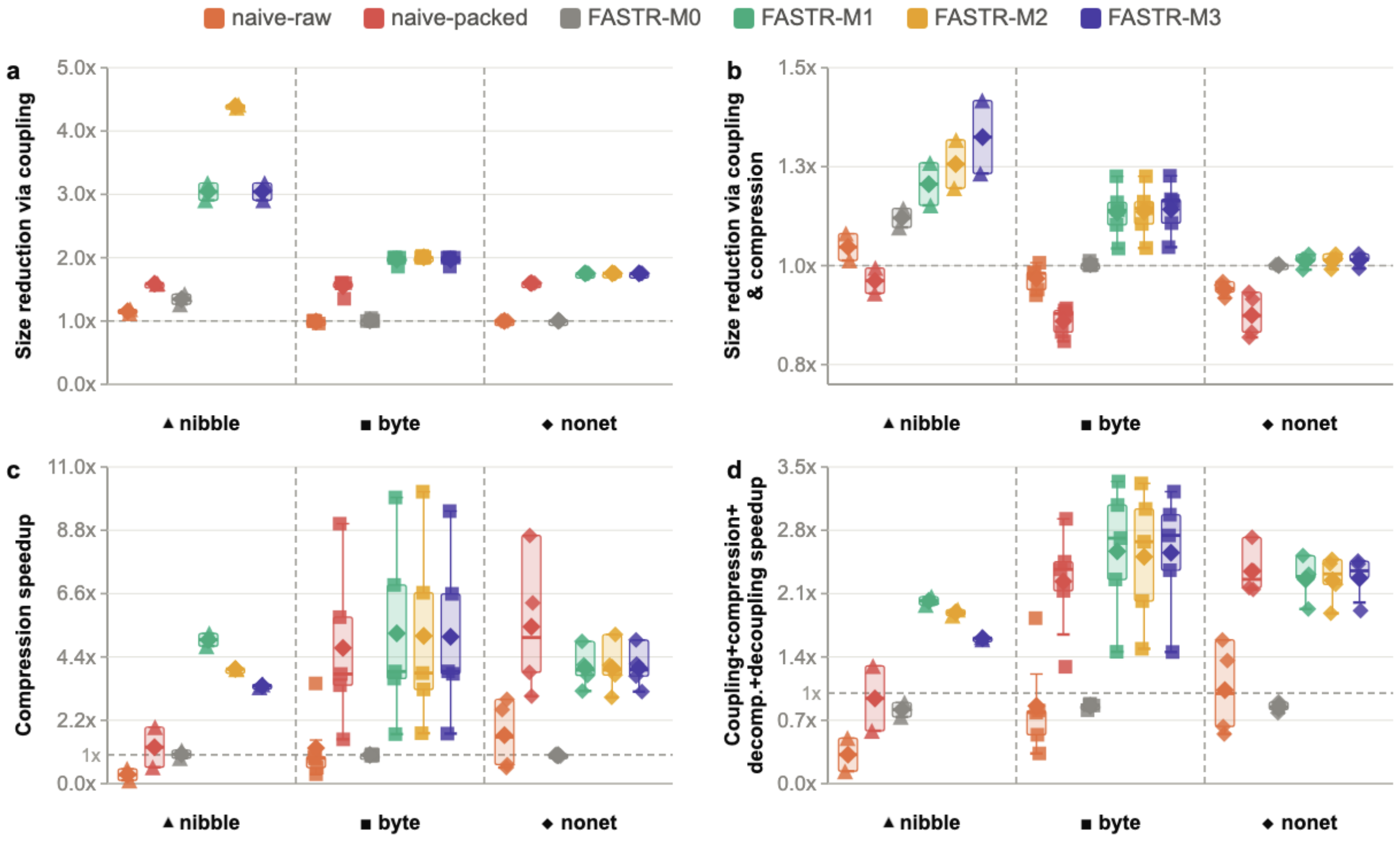

**Figure 2. FASTR base-quality coupling outperforms naive coupling approaches across all**

**storage and computational metrics.** All values are ratios relative to FASTQ (higher is better). Datasets are grouped by encoding class: ⍰ up to 4 quality scores, ■ up to 63 quality scores, and ◆ up to 94 quality scores. All benchmarks were performed using 16 CPU threads. (a) File size reduction relative to uncompressed FASTQ, reflecting the benefit of base-quality coupling alone without compression. (b) Compressed file size reduction relative to gzip compressed FASTQ, showing the additional gain from coupling prior to compression. (c) gzip compression speedup relative to gzipping FASTQ directly. (d) Full roundtrip speedup: FASTQ to FASTR coupling, gzip compression, gunzip decompression, and FASTR to FASTQ decoupling, relative to the equivalent gzip roundtrip on raw FASTQ.

Naive-packed coupling achieves moderate uncompressed file size reduction relative to FASTQ (1.14–1.59x). Critically, when gzip is applied to naive-packed output the resulting compressed files are consistently larger than gzip-compressed FASTQ across all 11 datasets (0.82–0.96x), demonstrating that structure-agnostic bit-packing actively degrades the statistical regularity that gzip exploits. The degraded compressibility means that gzip identifies fewer repeated patterns and terminates its compression passes more rapidly, paradoxically accelerating the compression step. On datasets with up to 63 (■) and up to 94 (◆) quality scores, gzip compresses naive-packed output 4.72x and 5.45x faster on average than gzipping FASTQ directly. On datasets with up to 4 quality scores (⍰) this speed advantage disappears entirely, with gzip compression of naive-packed output reaching as low as 0.57x of FASTQ compression speed. The full round-trip reflects the same pattern. Naive-packed achieves a 2.23x round-trip speedup on datasets with up to 63 (■) and 94 (◆) quality scores but only 0.95x on datasets with up to 4 quality scores (⍰), providing no meaningful advantage over simply gzipping FASTQ for binned Illumina data.

## FASTR implicit partitioned range encoding achieves consistent gains in storage efficiency, compression, and round-trip throughput

In contrast to naive coupling approaches, FASTR modes 1–3 consistently achieve the highest file size reduction across all datasets and encoding granularities, with the magnitude of reduction directly governed by the quality score alphabet size of the input data. Coupled data is up to 4.42x, 2.03x, and 1.76x smaller than FASTQ and up to 3.90x, 2.11x, and 1.75x smaller than naive-raw coupled data on datasets with up to 4 (⍰), 63 (■), and 94 (◆) quality scores respectively (Figure 2a). This demonstrates that the implicit partitioned range encoding adapts effectively to the full spectrum of sequencing technologies. FASTR-M0, which optimises only file headers while leaving the sequence body unchanged, offers near-identical file size to FASTQ on byte and nonet datasets, but achieves 1.26–1.43× reduction on nibble-encoded Illumina data where redundant header information constitutes a larger fraction of the total file. This serves as an internal control confirming that the gains of M1–M3 arise from sequence-level coupling rather than header compression alone.

When gzip is applied to base-quality coupled data, FASTR-M2 achieves the best balance of compressed ratio and compression speed. FASTR-M2 improves gzip compression ratio by up to 1.32x (1.26x on average) and compression speed by up to 10.14x (4.80x on average) relative to gzipping FASTQ directly (Figures 2b and 2c). The compressed size improvement is particularly pronounced on Illumina data, where read headers are often longer than the read sequence itself, making header optimization a substantial fraction of the overall gain. FASTR-M3 stores the coupled sequence body and the headers as two independently compressed files. It achieves only a marginal additional compressed size reduction over FASTR-M2 of up to 1.076x at the cost of up to 14.6% longer compression time on nibble-encoded datasets. The practical difference between M2 and M3 is therefore negligible for most workflows.

FASTR-M2 also provides substantial advantages across the full round-trip pipeline, encompassing coupling, compression, decompression, and decoupling relative to the FASTQ gzip–gunzip cycle. FASTR-M2 completes the round-trip up to 3.33x (2.18x on average) faster than FASTQ (Figure 2d). Datasets with up to 4 quality scores (⍰) show a consistent 1.95x speedup. Datasets with up to 63 quality scores (■) show the greatest variation (1.49-3.33x), averaging 2.32x. Datasets with up to 94 quality scores (◆) average 2.12x with a peak of 2.38x. Due to these benefits, all subsequent evaluations use only FASTR-M2 as a representative of FASTR.

## FASTR coupling universally enhances existing compression tools and sequencing data formats

We demonstrate that base-quality coupling (FASTR-M2) benefits compression performance by adapting and thoroughly evaluating eight widely used compression tools and formats, including SAM, BAM, XZ, pigz, RENANO, SPRING, SPRING-BSC, and Genozip , using 16 threads (Figure 3). Building SAM using base-quality coupled FASTQ is up to 2.75× faster (on average 1.81×) and produces a SAM output up to 3.51× smaller (on average 2.14×) compared to building SAM from plain FASTQ. Converting coupled SAM back to coupled FASTQ is up to 3.43× faster (on average 1.95×) and up to 3.89× smaller (on average 2.24×) than converting decoupled SAM back to decoupled FASTQ. BAM compression of base-quality coupled FASTQ achieves a maximum speedup of 2.63× (on average 1.97×) and up to 1.27× smaller (on average 1.12×) compared to BAM compression of decoupled FASTQ. Decompression of coupled BAM back to coupled FASTQ achieves a maximum speedup of 2.95× (on average 1.79×) and produces an output up to 3.89× smaller (on average 2.24×) than converting decoupled BAM back to decoupled FASTQ. We observe that conversion from FASTQ to SAM/BAM is inherently lossy with respect to read identifiers, as samtools truncates each identifier at the first whitespace character, discarding any metadata that follows. FASTR fundamentally addresses this by encoding the full read identifier information in its structured file header, enabling lossless reconstruction of the original FASTQ. These results demonstrate that FASTR coupling can directly reduce the storage footprint of the most widely deployed alignment formats through minimal changes to the SAM and BAM specification, specifically by coupling the base sequence and quality score columns. These results reveal a compelling case for FASTR-coupled BAM as a far more practical alternative to CRAM for long-term sequencing data storage (Supplementary Table 10). Coupled unaligned BAM compresses 4,500x, 101.7x, and 549x faster and produces a 1.03x, 2.41x, and 1.68x larger size compared to CRAM, on nibble-encoded (⍰), byte-encoded (■), and nonet-encoded (◆) datasets, respectively.

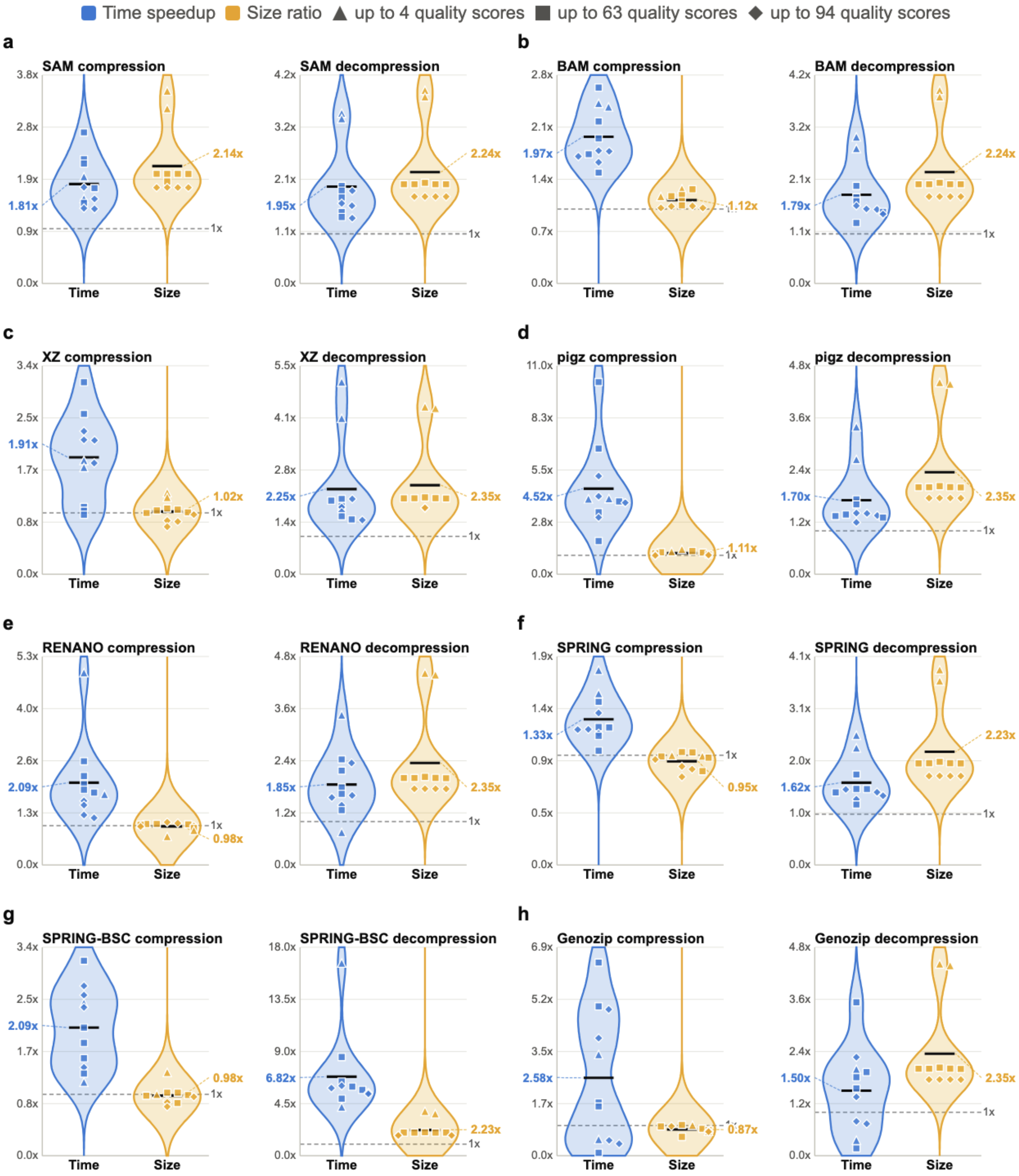

**Figure 3. Speedup and size reduction ratios for existing state-of-the-art compression tools and data formats, (a) SAM, (b) BAM, (c) XZ, (d) pigz, (e) RENANO, (f) SPRING, (g) SPRING-BSC, and (h) Genozip, after applying FASTR-M2 coupling across 11 sequencing datasets.** Blue violin plots show the speedup ratios and amber violin plots show the size reduction ratios across all datasets. The left violin of each pair shows compression, while the right violin shows decompression. The dashed line marks 1.0x (no improvement). The black bar is the average. Individual datasets are shown as encoding shape markers of ⍰, ■, and ◆ for datasets with up to

4, 63, and 94 quality scores respectively.

General-purpose compressors such as gzip (with its multithreaded version, pigz) and XZ require absolutely no modification to benefit from more structured FASTR coupled data. pigz on coupled-data achieves a compression speedup of up to 10.14× (on average 4.52×) and compression ratio of up to 1.32× higher (on average 1.11×) compared to pigz on decoupled data. Decompression of coupled pigz achieves a maximum speedup of 3.39× (on average 1.70×) and produces an output of up to 4.42× smaller (on average 2.35×) compared to decompression of decoupled pigz. XZ on coupled data achieves a maximum compression speedup of 3.13× (on average 1.91×) and produces an output of up to 1.33× smaller (on average 1.02×) compared to XZ on decoupled data. Decompression of coupled XZ achieves a maximum speedup of 5.07× (on average 2.25×) and produces an output of up to 4.42× smaller (on average 2.35×) compared to decompression of decoupled XZ. The modest compression size ratios for pigz and XZ are consistent with the findings in Figure 2, where compressed FASTR-M2 and FASTQ file sizes are already close. The dominant benefit for these tools is therefore in compression speed rather than compressed file size, driven by the substantially smaller and more structured FASTR input. These results confirm that improved byte distribution produced by FASTR coupling consistently drives improvement of general-purpose compressors.

The sequencing-specialised tools RENANO, SPRING, and SPRING-BSC each interact with FASTR coupling differently yet all benefit. RENANO was adapted to accept FASTR-coupled input by replacing its two separate range coding models, one for nucleotide bases and one for quality scores, with a single general-purpose byte-level range model. RENANO on coupled data achieves a maximum compression speedup of 4.89× (on average 2.09×) and produces a compressed output up to 1.09× smaller (on average 0.98×) compared to RENANO on decoupled data. Decompression achieves a maximum speedup of 3.46× (on average 1.85×) and produces an output up to 4.42× smaller (on average 2.35×). The near-unity compression size ratio reflects the fact that RENANO already exploits inter-base dependencies in its model, yet FASTR coupling accelerates compression by presenting the model with a more compact and structured byte stream that is inherently easier to compress.

FASTR coupled data is directly compatible with SPRING through the --fasta-input flag because FASTR reserves specific byte values such as 254 and 255 as record delimiters, producing a byte stream whose structure can be parsed as FASTA sequence records without any modification to its implementation. SPRING on FASTR-coupled data achieves a maximum compression speedup of 1.78× (on average 1.33×) and produces a compressed output up to 1.03× smaller (on average 0.95×) compared to SPRING on decoupled data. Decompression of coupled SPRING achieves a maximum speedup of 2.55× (on average 1.62×) and produces an output up to 3.84× smaller (on average 2.23×) compared to decompression of decoupled SPRING. We also introduce SPRING-BSC, a reimplementation of SPRING for FASTR-coupled data that retains the libbscz[20] block-sorting compressor at its core while applying it directly to the coupled byte stream, eliminating SPRING’s expensive computational steps such as header sorting and compression. This preserves the full compression power of libbsc (which is a general-purpose compressor) while operating on the compact coupled byte stream. SPRING-BSC achieves a maximum compression speedup of 3.18× (on average 2.09×) and a maximum compressed size reduction of 1.36× (on average 0.98×) compared to SPRING on decoupled data. The decompression of SPRING-BSC achieves a maximum speedup of 16.64× (on average 6.82×) and produces an output up to 3.84× smaller (on average 2.23×) compared to the decompression of SPRING on decoupled data. This demonstrates that purpose-built tools for the FASTR coupling can unlock substantially greater gains than those achieved through minimal adaptations.

Genozip is a commercialized compression tool incorporating sequence-aware and reference-based algorithms designed to exploit biological structure in genomic data. We leverage its general-purpose text file compression mode to compress FASTR-coupled data without requiring any implementation modifications. Despite this constraint, FASTR coupling improves Genozip performance on the majority of datasets, with a maximum compression speedup of 6.39× (on average 2.58×) and a maximum compressed size reduction of 1.02× (on average 0.87×). Decompression achieves a maximum speedup of 3.53× (on average 1.50×) and produces an output up to 4.42× smaller (on average 2.35×). Genozip is the only tool where coupling does not universally improve compression speed, showing slowdowns on four datasets. Unlike all other tools evaluated, Genozip does not expose its source code, which prevents us from adapting its FASTQ-specific implementation to better handle the FASTR byte distribution. The speedup gains already observed on the majority of datasets nevertheless suggest that a native FASTR integration within Genozip could deliver consistent improvements across all datasets.

We assess the impact of base-quality coupling on the complete roundtrip execution time comprising FASTQ to FASTR coupling, compression, decompression, and FASTR to FASTQ decoupling across the same 8 compression tools (Supplementary Figures 1, 2, 3). The coupling and decoupling steps together account for an average of 20% of the FASTQ compression and decompression baselines, confirming that the conversion overhead is modest relative to the compression workload it enables. Even when both conversion steps are included in the total roundtrip time, FASTR reduces execution time by up to 70.5% compared to compressing and decompressing the original FASTQ. For tools with fast coupled data compression such as pigz and SPRING-BSC, roundtrip savings reach 54% and 58% on average respectively. When the coupled FASTR file is treated as the standard input, meaning when compression and decompression are measured without conversion overhead and reflecting a workflow where data are stored natively in FASTR, execution time is reduced by up to 83.8% relative to FASTQ. The one exception is Genozip, whose adaptation to FASTR was restricted; all other seven tools benefit consistently and end-to-end from coupling.

## FASTR reduces sequencing data IO costs across reading, writing, and parsing operations

Another major benefit of FASTR coupling is the reduced IO cost across reading, writing, and parsing of sequencing data (Figure 4a). Reading FASTR files achieves a maximum speedup of 7.93× (on average 3.16×) over plain FASTQ across all 11 datasets. When reading gzip-compressed files, FASTR+gzip achieves a maximum read speedup of 2.52× (on average 1.62×) compared to FASTQ+gzip. The smaller speedup under gzip compression is expected for two reasons. First, the compressed file sizes of FASTR and FASTQ are already close (1.01 to 1.32× difference, Figure 2b), leaving less file size reduction for IO to exploit. Second, reading gzip-compressed files involves on-the-fly decompression through zlib, which adds a CPU-bound processing cost that partially masks the IO benefit of the smaller FASTR file size. This IO benefit under gzip comes on top of the substantially faster gzip compression demonstrated in the previous sections across all datasets.

Reading FASTR-coupled data and writing it back is up to 5.59× faster (on average 2.61×) than doing so for plain FASTQ. Reading gzipped coupled data and writing it back as uncompressed data is up to 2.49× faster (on average 1.66×) compared to doing so to gzipped FASTQ. Reading FASTR-coupled data and parsing it to calculate average read quality per each read is up to 6.12× faster (on average 2.51×) compared to doing so for plain FASTQ. Reading gzipped coupled data and calculating average read quality is up to 2.37× faster (on average 1.59×) than doing so for gzipped FASTQ. The consistent scaling of parse speedup with read speedup across all encoding granularities indicates that parsing cost is dominated by IO time rather than decoding complexity, confirming that FASTR compact representation reduces pipeline overhead at every stage of data access.

Given the demonstrated benefits of FASTR coupling on reading, writing, and parsing, a natural question is whether existing widely used tools can adopt FASTR-coupled data directly without any degradation in performance or accuracy. We answer this affirmatively by enabling minimap2[31], the most widely used read mapping tool, to natively accept FASTR-coupled data through a minimal modification to kseq, the sequence reading and parsing component of the klib library. Across all three encoding granularities, minimap2 produces identical primary alignment outputs compared to their plain FASTQ inputs (Supplementary Table 12). This confirms that FASTR coupling introduces no change to alignment logic or accuracy. Despite requiring an internal decoupling step to produce standard SAM output, minimap2 still runs slightly faster on FASTR-coupled input because the IO benefit of reading a smaller file compensates for the added decoupling cost. Furthermore, because FASTR stores redundant read identifier information once in the file header, the output SAM file is slightly smaller than that produced from plain FASTQ, delivering an additional storage benefit downstream at no extra cost.

**a**

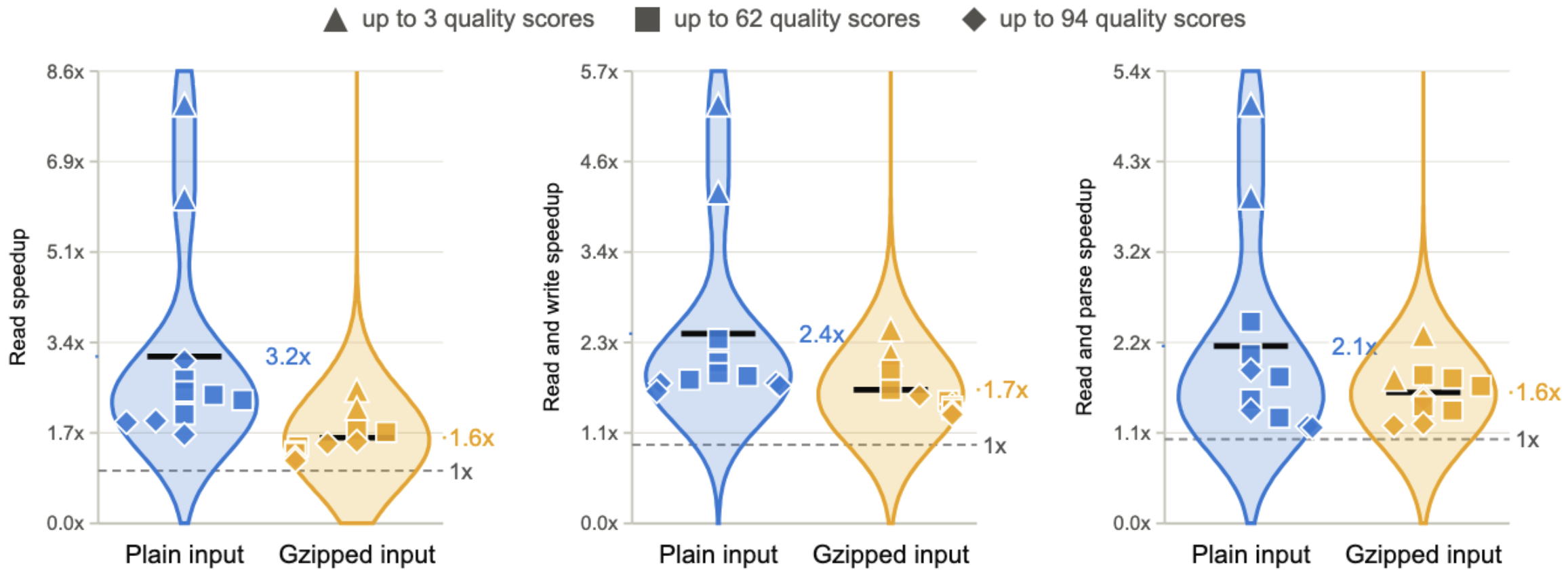

**b**

| Format | Size | Storage /mo | Archive /mo | Egress | Region | Compress | Decompress | Compute |
|---|---|---|---|---|---|---|---|---|
| **S3 SPRING-BSC ▲** | 3.13 GB | **$0.072** | **$0.003** | **$0.281** | **$0.031** | **$0.033** | **$0.020** | **$1.103** |
| **S3 SPRING-BSC ■** | 12.53 GB | $0.288 | **$0.012** | **$1.128** | **$0.125** | **$0.058** | **$0.024** | **$1.103** |
| **S3 SPRING-BSC ◆** | 16.96 GB | $0.390 | **$0.017** | **$1.527** | **$0.170** | **$0.065** | **$0.031** | **$1.103** |
| **HealthOmics ▲** | 21.66 Gbases | $0.125 | $0.025 | $0.573 | $0.064 | $0.100 | $0.028 | $1.489 |
| **HealthOmics ■** | 24.97 Gbases | **$0.144** | $0.029 | $1.487 | $0.165 | $0.244 | $0.034 | $1.489 |
| **HealthOmics ◆** | 24.93 Gbases | **$0.144** | $0.029 | $1.848 | $0.205 | $0.227 | $0.037 | $1.489 |

**c**

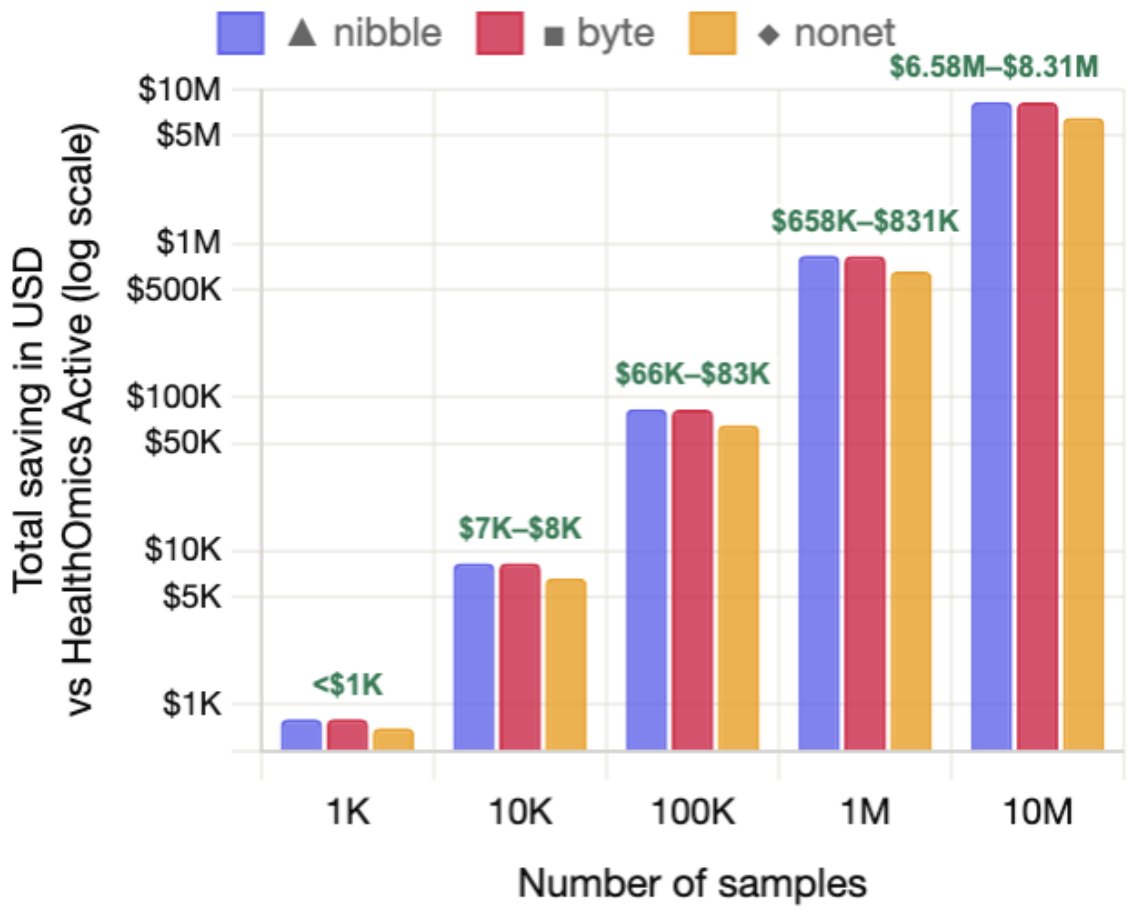

$6.58M–$8.31M estimated annual saving at 10M samples

**d**

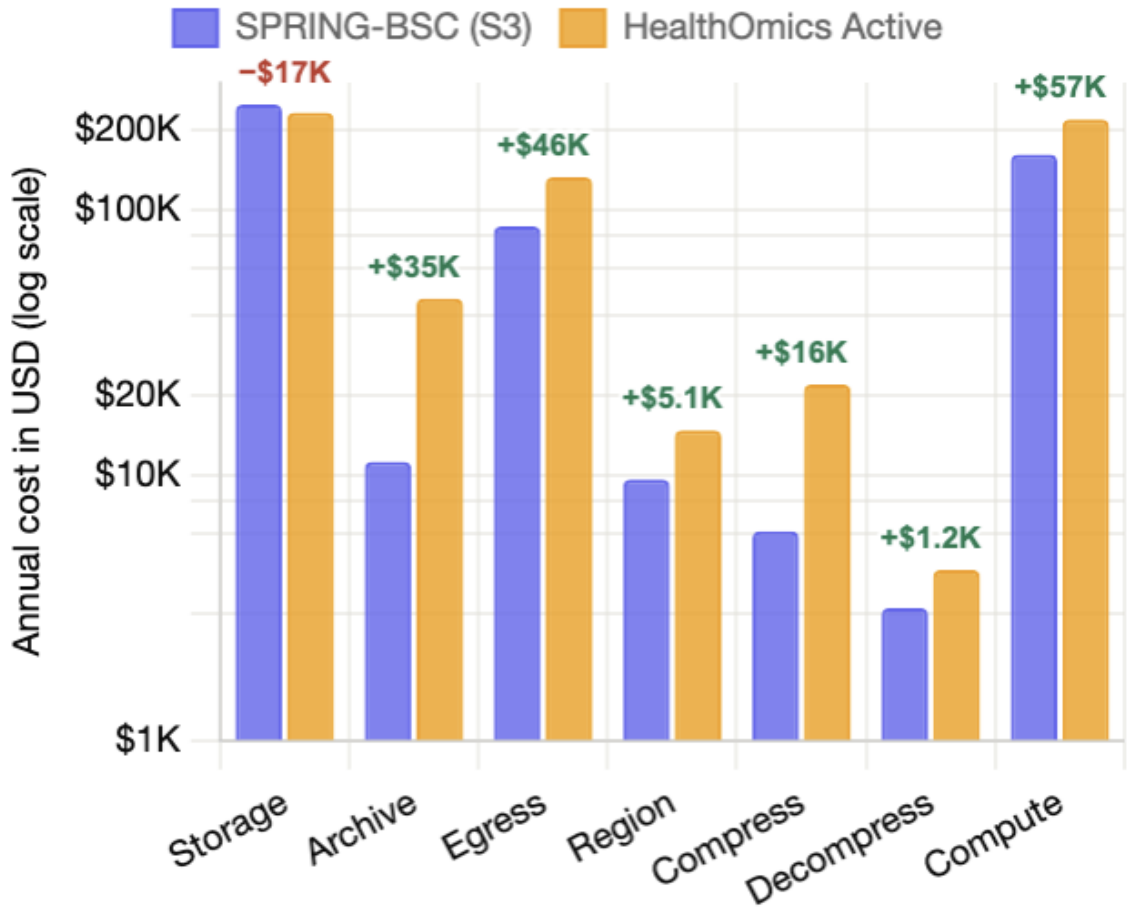

~$143K estimated net annual saving for the Broad Institute

**Figure 4. FASTR coupling drives IO speedup and proportional cloud cost savings across storage, transfer, and compute.** (a) FASTR IO speedup ratios across 11 datasets for read,

write, and parse operations, relative to plain FASTQ (blue) and gzip-compressed FASTQ (amber). Datasets are annotated by encoding granularity: ⍰ up to 4 quality scores; ■ up to 63; ◆ up to 94. Dashed line marks 1.0x (no speedup) and the black bar shows the average. All experiments used 16 threads. (b) Per-sample cost breakdown (50 GB FASTQ input, AWS US East, August 2026) comparing compressed genomic data (via SPRING-BSC) on S3 Standard against HealthOmics Active (via gzip) across three encoding types and six cost categories. Bold values indicate the lower cost per column between FASTR+bsc and HealthOmics for each encoding. (c) Total annual cost saving (SPRING-BSC on S3 vs HealthOmics Active) across cohort sizes from 1K to 10M samples, shown separately for each encoding type on a log scale. (d) Breakdown of estimated annual cost saving for the Broad Institute (146,365 samples/year) by cost category. The net saving is approximately $143K/year (including $35K from archive storage tier savings).

## FASTR coupling reduces cloud costs by up to 35% over HealthOmics, saving hundreds of thousands to millions of dollars per cohort

Sequencing data storage and transfer costs represent a substantial and growing burden for genomics organisations operating at scale. Cloud providers charge for genomic data storage and movement based on the volume of data, either per byte or per base. We used Amazon Web Services (AWS) as a representative cloud platform offering two primary storage tiers for sequencing data: S3 Standard object storage charging per GB/month, and AWS HealthOmics sequence store charging per Gbase/month. The HealthOmics is a purpose-built genomic storage service that accepts only gzipped FASTQ, BAM, or CRAM and charges per sequenced base regardless of file format or compression. We estimated per-sample costs across six categories, namely storage (both active and archive), internet egress, cross-region transfer, compression compute, decompression compute, and pipeline compute, comparing SPRING-BSC on S3 Standard against HealthOmics Active as the reference scenario (Figure 4b). We use AWS pricing as of August 2026 and report separately for the three FASTR encoding granularity: nibble encoded data (⍰, mean 4.39x size reduction), byte encoded data (■, mean 2.01x), and nonet encoded data (◆, mean 1.75x).

SPRING-BSC on S3 Standard achieves a lower total per-sample cost than HealthOmics Active across all three encoding types. For nibble encoded data the total per-sample cost falls from $2.379 to $1.540, a saving of $0.839 per sample (35%). For byte encoded data the saving is

$0.837 per sample (23%), and for nonet encoded data $0.664 per sample (17%). The dominant contributor is pipeline compute, where running Parabricks DeepVariant on EC2 (g6.4xlarge, $1.1027 per run) costs $0.386 less per sample than on HealthOmics Private Workflows (omics.g6.4xlarge, $1.4886 per run) using an equivalent instance, regardless of encoding type. Egress savings are the second largest contributor, ranging from $0.292 per sample for nibble encoded data to $0.321 for nonet. SPRING-BSC on S3 beats HealthOmics on archive storage across all three encoding types ($0.003 to $0.017 per month versus $0.025 to $0.029). For active storage, nibble encoded SPRING-BSC ($0.072 per month) also beats HealthOmics ($0.144 per month) owing to the small size of nibble encoded data. For byte and nonet encodings, HealthOmics Active storage ($0.144 per month) is cheaper than SPRING-BSC on S3 Standard ($0.288 and $0.390 respectively), since HealthOmics per-base pricing is competitive for high quality full alphabet data where size reductions are more modest. Nevertheless, since FASTR enables lower costs across all other categories on S3, keeping byte and nonet encoded data on S3 Standard remains overall more cost-effective, as reflected in the total per-sample savings of $0.837 and $0.664, respectively.

These savings grow linearly with cohort size and are additive across cost categories (Figure 4c). At one million samples the total saving per processing cycle ranges from $658K for nonet encoded data to $831K for nibble encoded data. At ten million samples these figures reach $6.58 million and $8.31 million respectively, demonstrating that the economic case for FASTR adoption strengthens proportionally with sequencing throughput. To illustrate aggregate institutional impact, we estimate annual cloud costs for the Broad Institute, which generates approximately 20 TB[36] of genomic data per day from a fleet of 45 Illumina instruments, 22 PacBio instruments, and 2 Oxford Nanopore instruments[37] (Figure 4d). SPRING-BSC on S3 Standard reduces the Broad's annual total cost from $711K (FASTQ+gzip) to $514K, a saving of $197K per year. Compared to HealthOmics Active ($622K annually), SPRING-BSC saves approximately $143K per year including archive tier savings, with the largest contributions from pipeline compute ($57K), egress ($46K), and archive storage ($35K), partially offset by a $17K storage disadvantage at active tier pricing. These projections are conservative in that they

assume a fixed daily output and do not account for continued growth in sequencing throughput, suggesting that real-world savings at institutions of comparable or larger scale would exceed these estimates. Beyond single-run costs, genomics pipelines access the same sample across multiple analytical steps, meaning egress, compute, and transfer savings multiply with every step applied. As cohort sizes grow toward tens of millions of participants in national biobanks and federated research networks, FASTR coupling represents a directly quantifiable and scalable economic advantage for any organisation operating genomics workloads at cloud scale.

## Discussion

The results presented here demonstrate that the foundational inefficiency in genomic data is representational. By efficiently coupling each base with its quality score into a single numeric value through a purpose-built partitioned range encoding, our approach exploits a joint encoding space formed by their natural co-occurrence during sequencing. The result is genomic data that is simultaneously smaller, faster to read, write, and parse, and faster to compress and decompress, while remaining directly compatible with the existing tool ecosystem. As sequencing costs continue to fall and cohort sizes grow toward tens of millions of samples in national biobanks and federated research networks, the cost of storing, transferring, and processing genomic data will represent an increasingly significant fraction of the total cost of large-scale genomic studies[38,39]. FASTR directly reduces this growing burden, with the greatest impact felt by resource-constrained hospitals and research institutes. Our approach directly supports the FAIR principles[40] of findability, accessibility, interoperability, and reusability by preserving global file header and read headers as structured, human-readable plain-text. It transforms only the genomic content into a processing-friendly compact numeric representation. This design choice ensures that FASTR is not only more efficient but more logically organised than any format that stores bases and quality scores as separate fields.

Broad adoption of a new sequencing data format requires that the transition cost for existing tools and workflows be as low as possible. We have taken deliberate steps to natively support a large number of tools with minimal code changes by updating klib, a widely used sequence parsing library, and demonstrating end-to-end integration with minimap2, a central component of many genomic analysis pipelines. The remaining transition cost is further reduced by the rapid advancement of large language models (LLMs)[41], which can now assist developers in adapting existing bioinformatics tools to natively consume the coupled representation at scale, lowering the barrier to adoption across the broader tool ecosystem. Basecallers represent the natural next integration point, as emitting FASTR directly would eliminate the intermediate FASTQ representation entirely and enable more efficient real-time and adaptive sequencing workflows. A new generation of tools that consume coupled base-quality integers directly as atomic units could unlock further gains in cache efficiency and instruction throughput. Completing this transition at scale will require a formal specification, community governance through the National Institute of Standards and Technology (NIST) and the Global Alliance for Genomics and Health (GA4GH), and acceptance by major cloud genomic services.

A counterintuitive but important property of FASTR is that its advantage grows as sequencing technology improves, since shrinking quality alphabets translate directly into denser encodings and smaller files, a benefit that no format storing bases and quality scores as separate fields can exploit. The current three FASTR granularities could be extended with more encodings that match each platform's actual quality alphabet more precisely. Importantly, FASTR does not replace the existing genomic data ecosystem but rather supports, extends, and enriches it. Being independent of any particular compression algorithm or genomic file format, FASTR acts as a representational layer that every existing and future tool can benefit from, whether through direct integration or as an intermediate representation within existing pipelines. As long as sequencing instruments remain imperfect, quality scores will remain an essential component of sequencing data and FASTR will remain relevant. The hundreds of petabytes of sequencing data already deposited in public archives such as the SRA ensure that the coupled representation has immediate value for existing data long before any future sequencing technology arrives.

# Methods

A FASTR file has two parts: a global file header carrying metadata and all decoding parameters, and a body of read records that store each base coupled with its quality score as a single value. FASTR encodes the body at one of three granularities, nibble, byte, or nonet, selected automatically based on the number of distinct quality score values in the input so the result is lossless. The selected mode, granularity, band boundaries, and quality mapping are all recorded in the header, so the decoder reconstructs the input with no user-supplied flags. Conversion runs in three stages. The input is read in chunks, and each chunk is processed independently by a worker thread, so conversion parallelizes across cores with low memory overhead. Within each chunk, read headers are split into a shared static template and per-read variable identifiers. At parse time the coupled values are usable directly in numeric form, or decoupled back into separate base and quality values with a single lookup-table operation, depending on the downstream analysis. We used Claude (Opus 4.8 and Opus 5.5) to assist with the implementation, debugging, and optimization of FASTR and the compression tools evaluated in this study. We rigorously tested all implementations and verified their correctness and functionality.

## Global file header and metadata encoding

The FASTR global file header serves three purposes: it records provenance metadata that FASTQ commonly omits, it removes the repeated text that FASTQ stores redundantly in every read record, and it preserves the full read header losslessly where alignment formats discard it. Header lines come before the first read record and follow a simple `#KEY=VALUE` syntax, so parsers can tell header lines from read records at a glance, since read records begin with `@` in both FASTQ and FASTR. The first line, `#FILE-TYPE=FASTR`, acts as a marker that identifies the format from the very first bytes of the file. Because the header sits at the start of the file, all decoding parameters and metadata are available before any read is processed. Parsers ignore unknown keys, validate critical fields such as encoding parameters, and can extend the header with new lines as needs evolve.

The header captures three kinds of metadata (Table 1). Provenance fields (accession, instrument, sample, run number, run date, run start time, flow cell) preserve sample information that FASTQ commonly discards. Data-property fields (data type, encoding granularity, quality mapping, paired-end status) describe the input data. Decoding fields (conversion mode, partition boundaries, quality mapping, quality decode, N-base quality, second header flag, length flag, and header reconstruction template) carry everything needed to parse the file correctly and to reconstruct the original FASTQ deterministically, without external information or user-supplied flags. Storing this configuration once makes FASTR files self-describing and reproducible without inflating their size. FASTR assembles this header by analyzing the read headers themselves, using the parsing and template-extraction procedure described next. The resulting size reduction is substantial, and largest for Illumina data, where the read header is often longer than the read sequence itself. By lifting the content shared across those records into the file header and storing it once, FASTR eliminates a dominant source of redundancy before any compression is applied.

**Table 1. The global file header produced by FASTR.** Every FASTR file begins with these 21 metadata fields (`#FILE-TYPE` through `#STRUCTURE`) in the order shown. Empty values indicate metadata that was absent or not applicable for this example.

| # | Header field (example) | Description of each line |
| --- | --- | --- |
| 1 | `#FILE-TYPE=FASTR` | Marker identifying the file as FASTR |
| 2 | `#MODE=2` | Conversion mode: 0, 1, 2, or 3 |
| 3 | `#VERSION=2.2.0` | FASTR format version |
| 4 | `#SEQ-TYPE=pacbio_hifi_sra` | Data type (illumina, ont, pacbio_hifi, pacbio_clr, sra, adaptive, none) |
| 5 | `#QUALITY_MAP=1,2,25,...` | Mapping from input Phred values to encoded quality bins |
| 6 | `#QUALITY_DECODE=...` | Exact bin-to-Phred values for lossless decoding. |
| 7 | `#ACCESSION=ERR15998594` | NCBI accession number |
| 8 | `#INSTRUMENT=m84158` | Sequencing instrument code |
| 9 | `#SAMPLE-ID=` | Biological sample identifier |
| 10 | `#RUN-NUMBER=` | Sequencing run identifier |
| 11 | `#RUN-DATE(YYYYMMDD)=251015` | Sequencing run date |
| 12 | #RUN-START-TIME=170119 | Sequencing run start time |
| 13 | #FLOW-CELL= | Flow cell identifier |
| 14 | #GRAY_VALS=0,1,64,127,190 | Partitioned range encoding: lower bound per base (N, A, C, G, T) |
| 15 | #ENCODING=byte | Encoding granularity: nibble, byte, or nonet |
| 16 | #LENGTH= | Is sequence length included in the read header? |
| 17 | #SECOND_HEAD= | Is the header repeated after the '+' line? |
| 18 | #N_QUALITY= | ASCII quality character used for N-base positions |
| 19 | #PAIRED-END= | Is the data paired-end? |
| 20 | #PAIRED-END-SAME-FILE= | Is paired-end data stored in the same file? |
| 21 | #STRUCTURE=ERR15998594.{REPEATING_1} m84158_251015_170119_s2/{REPEATING_2}/ccs | Template used to reconstruct the read header |

## Read record structure and stream framing

FASTR extracts the file header metadata by analyzing the read headers of the input file. For each supported header standard, including recent and old Illumina, PacBio HiFi and CLR, Oxford Nanopore, and their SRA variants, FASTR splits the header on that platform's field delimiter and sorts the fields into two groups (Table 2). Constant fields such as instrument, run, flow cell, and lane are lifted into the file header as common metadata and captured in the `#STRUCTURE` template using fixed literals and named `{REPEATING_N}` placeholders. The per-read fields such as tile, coordinates, read number, and index remain with each record as a single compact identifier string. An Illumina header of ten colon-separated fields reduces to seven variable values, while a PacBio HiFi header collapses to the PacBio ZMW hole number in addition to optional strand. Because the template records exact delimiters and spacing, the full original header is reconstructed byte for byte on conversion back to FASTQ. Unlike SAM, BAM, and CRAM, which retain only the read name up to the first whitespace and permanently discard everything after it, FASTR stores the complete header losslessly.

After the file header, FASTR stores the read records. A record occupies one, two, or four lines depending on the mode: mode 0 writes a header line and the plain-text sequence; modes 1 and 2 write a header line and the encoded body; mode 3 writes only the encoded body and diverts the headers to a separate `_headers.txt` sidecar file. In every case the encoded body of one read is a single line terminated by a newline, so the file can be scanned as newline-delimited records without storing an explicit length per read. Keeping each record on a single line requires that no encoded byte collide with the two characters that structure the stream: the newline (ASCII 10), which separates records, and @ (ASCII 64), which marks the start of a read. FASTR reserves the values 253, 254, and 255 across all granularities for stream framing and escaping, ensuring no valid base-quality pair can collide with these structural characters (Figure 1). Because records are newline-delimited and the reserved bytes cannot occur inside them, FASTR is directly compatible with tools that expect FASTA-like records. SPRING, for example, compresses FASTR files through its existing `--fasta-input` flag with no modification to its source code, and general-purpose compressors operate on the same cleanly framed stream. Worker threads locate record boundaries independently and process chunks in parallel without coordination. The conversion pipeline reads the input in fixed-size chunks, encodes each chunk in a separate worker thread, and writes the results in order, so throughput scales with the number of available cores while memory overhead stays proportional to the chunk size rather than the file size.

**Table 2. FASTQ read header structure for different standards**

| **Standard** | **Header Format Structure (**black: static template, red: variable identifier, blue: paired-end**)** |
| --- | --- |
| **Illumina (Casava 1.8+)** | @<instrument>:<run>:<flowcell>:<lane>:<tile>:<x>:<y> <read>:<is_filtered>:<control>:<index> |
| **Illumina_SRA** | @<sra_accession>.<read_number> <original_illumina_header> length=<length> |
| **Illumina_Old** | @<instrument>:<lane>:<tile>:<x>:<y>#<index>/<read> |
| **PacBio HiFi** | @<instrument_dateYYYYMMDD_time>/<zmw>/ccs extra tags |
| **PacBio_HiFi_SRA** | @<sra_accession>.<read_number> <original_pacbio_header> length=<length> |
| **PacBio CLR** | @<instrument_dateYYYYMMDD_time>/<zmw>/<start>_<end> |
| **PacBio_CLR_SRA** | @<sra_accession>.<read_number> <original_pacbio_header> length=<length> |
| **ONT** | @<uuid> runid=<runid> read=<read> ch=<channel> start_time=<timestamp> |
| **ONT_SRA** | @<sra_accession>.<read_number> <original_ont_header> length=<length> |

## Implicit partitioned range encoding

For byte and nonet encoding, the band starts are N: 0, A: 1, C: 64, G: 127, and T or U: 190, giving 63 quality levels per informative base (offsets 0 to 62) and leaving 253 to 255 reserved (Figure 1). For nibble encoding, the bands are N: 0, A: 1 to 3, C: 4 to 6, G: 7 to 9, and T or U: 10 to 12, supporting 3 quality levels per base; values 13 to 15 are reserved. Two nibble-encoded values are packed into one byte with the first pair in the high four bits and the second in the low four bits. Across all three granularities, any encoded byte equal to the newline (ASCII 10) is substituted with 255 and any byte equal to @ (ASCII 64) is substituted with 254 before writing; the decoder reverses both substitutions through a 256-entry lookup table. The value 253 is additionally reserved as the nonet plane separator and is never reachable from the byte or nibble encoding paths.

In nonet encoding, the byte plane carries each quality value in the range 0 to 62 using the band layout above. For positions whose quality exceeds 62, the stored byte-plane offset is q minus 63, and the corresponding bit in the second plane is set. The decoder adds 63 to the byte-plane offset wherever the flag bit is set, recovering the full quality value. The second plane is a compact bit array packed seven bits per byte with the eighth bit permanently set, so every byte has a minimum value of 128 and can never equal the newline or @ character, making this plane inherently safe without any escaping. The two planes are separated by the reserved value 253, which is unreachable from the escaped byte plane and therefore serves as an unambiguous in-record delimiter. Together the two planes represent the full 94-value Phred range losslessly.

Each input raw ASCII quality character is converted to a Phred value by subtracting the platform-specific offset, then mapped to a band offset through a quality lookup table. Both steps are collapsed into a single 256x256 flat table at runtime indexed by raw base and raw quality ASCII, so encoding a base and its quality score is a single array access. By default, byte encoding maps Phred 0 to 62 losslessly to offsets 0 to 62 and caps values above 62 to offset 62. Nibble encoding is lossless when the data has at most 3 distinct quality values, mapping them directly to the 3 available offsets and recording the exact per-bin decode representatives in `#QUALITY_DECODE`. When nibble is chosen explicitly for data with more distinct values, quality scores are binned into fixed low (Phred 0 to 19), medium (Phred 20 to 29), and high (Phred 30 to 93) tiers, which is lossy. Nonet bypasses the lookup table entirely and stores the full 94-value Phred range losslessly through its two-plane layout. Users can adjust the default capping behavior or remap individual quality values through two override options available for byte and nibble encoding only. `--qual_linear` maps the full 0 to 93 range uniformly onto the available offsets with at most one Phred unit of error. `--qual_lookup` accepts a two-column file that maps every Phred value 0 to 93 to any target offset, allowing arbitrary quantization, custom binning, or platform-specific remapping, including setting the quality value assigned to N bases on decoding. All quality processing parameters are stored in the file header so the decoder reconstructs quality values deterministically without user-supplied flags.

## Read, write, and parse benchmarking

All IO benchmarks were implemented in C using kseq from the klib library, a widely used parser for FASTQ files in omics tools including BWA, minimap2, and seqtk. kseq provides buffered line-level parsing and transparently supports both plain and gzip-compressed input through zlib, using a 16 KB internal stream buffer. For FASTR, we implemented an equivalent parser, kseq_FASTR, that adopts the identical IO framing as kseq, using the same zlib handle, the same 16 KB internal stream buffer, and the same line-reading primitive, so that any difference in measured wall-clock time reflects file size and format structure. For the read benchmark, both parsers open the input file and iterate through all records counting sequences and total sequence length, with no decoding of base or quality values, isolating the cost of IO and record framing. For the write benchmark, each program reads the input (plain or gzipped), parses every record, and writes it back to an uncompressed output file in its native format. The measured time therefore covers the full read-parse-write pipeline in a single pass.

For the parse benchmark, both implementations compute the mean Phred quality score across all bases in the file. For FASTQ, a precomputed 256-entry lookup table maps each ASCII quality character directly to its Phred value. For FASTR, quality decoding depends on the encoding granularity and is resolved once at startup by parsing the file header. For byte encoding, a flat 256-entry per-byte lookup table maps each encoded byte directly to its Phred value in one array access. For nibble encoding, a precomputed lookup table maps each packed byte to the summed Phred value and base count of both nibbles at once, processing two bases per array access. For nonet encoding, the byte plane is decoded via a per-byte lookup table and the bit plane is processed seven bases at a time using a precomputed expansion table that adds the 63 offset for flagged positions without per-base branching. In all cases the algorithmic complexity per base is equivalent between FASTQ and FASTR, ensuring the parse benchmark measures IO, record framing, and quality extraction under identical conditions. All experiments used 16 threads.

## Cloud cost estimation

Cloud cost savings were estimated using Amazon Web Services (AWS) as a representative cloud platform, applying publicly available pricing for the US East (N. Virginia) region as of August 2026. Costs were computed for six categories: S3 Standard object storage (with S3 Intelligent-Tiering Deep Archive as a cold-storage alternative), AWS HealthOmics Active sequence store (with HealthOmics Archive as a cold-storage alternative), internet egress, cross-region data replication, and compression and decompression compute. We assume a 50 GB uncompressed FASTQ input file. Stored file sizes were derived from benchmark measurements for each encoding type, with all files encoded in FASTR-M2 and subsequently compressed with SPRING-BSC: nibble encoding ($\leq 4$ distinct Phred quality score values; $n = 2$ datasets) yielded a mean stored size of 3.13 GB (15.97x reduction relative to raw FASTQ), byte encoding ($\leq 63$ quality score values; $n = 5$ datasets) 12.53 GB (3.99x), and nonet encoding ($\leq 94$ quality score values; $n = 4$ datasets) 16.96 GB (2.95x).

**Storage costs.** S3 Standard storage was priced at $0.023 per GB per month (first 50 TB tier). For AWS HealthOmics Active sequence store, which charges $0.005769 per gigabase per month, stored sizes in gigabases were derived from FASTQ reconstruction benchmarks: 21.66

Gbases (nibble), 24.97 Gbases (byte), and 24.93 Gbases (nonet) per 50 GB FASTQ input. Because HealthOmics does not accept FASTR format, FASTR files (and their compressed versions) are stored on S3 Standard.

**Internet egress and cross-region replication costs.** Both S3 and HealthOmics have the same price for an internet egress of $0.09 per GB (first 10 TB per month tier) and a cross-region replication of $0.010 per GB. For the HealthOmics, replication cost is applied to the byte-equivalent gzip FASTQ size rather than the native gigabase count, because HealthOmics exports data as gzip-compressed FASTQ and it is that byte volume that traverses the network on replication.

**Compression and decompression compute costs.** Compression and decompression were benchmarked on an AWS c6a.4xlarge instance (16 vCPU; on-demand rate $0.612 per hour). The per-sample compute cost for each operation was scaled to a 50 GB FASTQ reference input using the formula cost ($) = wall_s x (50 / fastq_ref_gb) / 3600 x 0.612, where wall_s is the measured wall-clock time in seconds and fastq_ref_gb is the uncompressed FASTQ size for the same benchmark dataset, enabling all tools to be compared on a common 50 GB basis.

**Scaling to cohort size.** Per-sample savings for each cost category were summed to obtain a total saving per sample for each encoding type, then multiplied by cohort sizes ranging from 1,000 to 10,000,000 samples to produce the cumulative saving curves (Figure 4c). Savings are reported relative to storing and processing raw FASTQ on S3 Standard.

**Broad Institute case study.** Annual savings were estimated for the Broad Institute based on an annual throughput of 146,365 samples comprising 95,265 nibble (65.1%), 46,720 byte (31.9%), and 4,380 nonet (3.0%) samples, corresponding to 401 samples per day (146,365 samples/365 days) at 50 GB each (401 × 50 GB = 20.05 TB per day; 3,339,232 total gigabases per year). Annual costs at fleet scale apply an S3 Standard blended rate of approximately $0.021 per GB per month, applicable when aggregate stored volume exceeds 500 TB. Annual storage,

egress, and cross-region replication savings were computed by summing per-sample savings weighted by sample counts for each type, with storage costs multiplied by 12 to annualize; compression and decompression are treated as one-time per-sample expenditures.

## Data availability

This study used publicly available data for evaluation. We provide the exact sources and direct links to the sequencing read sets in Supplementary Table 1. All other data supporting the findings described in this manuscript are available in the article and its Supplementary Information files.

## Code availability

FASTR code is available at: https://github.com/ALSER-Lab/FASTR.

## Acknowledgment

We thank the organizers and attendees of RECOMB-Seq 2026, CGSI 2026, and PASC 2026 for their valuable feedback and discussion when presenting this work. We thank Richard Durbin (University of Cambridge) and Rayan Chikhi (Institut Pasteur & CNRS) for their valuable suggestions and feedback during RECOMB-Seq 2026. The authors acknowledge the Computational Genomics Summer Institute (CGSI), funded by NIH GM135043, which fostered international collaboration among the groups involved in this project.

## Author Contributions

M.A. conceived of the presented idea. M.A. and A.T. implemented the tool. All authors wrote, reviewed, and edited the manuscript. All authors discussed the text and commented on the manuscript. All authors read and approved the final manuscript. M.A. supervised the study.

## Competing Interests

C.A. is a co-founder of Lidya Genomics. All other authors declare no competing interests.

**Funding**

M.A. acknowledges funding support from Georgia State University (GSU), comprising a startup fund jointly provided by the Department of Computer Science and the College of Arts and Sciences, and a Faculty Internal Grant (FIG). M.A. also acknowledges two industrial grants from Advanced Micro Devices (AMD), Inc. This work was supported in part by Advanced Micro Devices, Inc. under the AMD University Program’s AI & HPC Cluster.

**Supplementary Table 1. Summary of datasets used for evaluation, sorted by FASTQ file size.** We refer to the datasets that have up to 4, 63, and 94 quality scores as ⍰, ■, and ◆, respectively.

| Dataset | Technology, instrument, organism | Source | FASTQ size | Number of reads | Range of quality scores for ACGT data | FASTR Encoding |
| --- | --- | --- | --- | --- | --- | --- |
| SRR37749835 | Illumina, MiSeq, Candidozyma auris | https://www.ncbi.nlm.nih.gov/sra/?term=SRR37749835 | 1.12 GB | 1,854,718 | 1 (⍰) | 4-bit / nibble |
| Mason | Illumina, simulated, Homo sapiens | Mason | 2.23 GB | 10,000,000 | 41 (■) | 8-bit / byte |
| ERR13491966 | PacBio HiFi, Revio, Homo sapiens | https://www.ncbi.nlm.nih.gov/sra/?term=ERR13491966 | 5.98 GB | 130,589 | 7 (■) | 8-bit / byte |
| SRR33464820 | Oxford Nanopore, PromethION, Homo sapiens | https://www.ncbi.nlm.nih.gov/sra/?term=SRR33464820 | 8.01 GB | 178,598 | 88 (◆) | 9-bit / nonet |
| ERR15909551 | Illumina, NextSeq 2000, Homo sapiens | https://www.ncbi.nlm.nih.gov/sra/?term=ERR15909551 | 17.29 GB | 44,202,276 | 3 (⍰) | 4-bit / nibble |
| SRR37324004 | Oxford Nanopore, PromethION, Homo sapiens | https://www.ncbi.nlm.nih.gov/sra/?term=SRR37324004 | 44.32 GB | 1,204,292 | 50 (■) | 8-bit / byte |
| SRR37629892 | PacBio HiFi, Sequel II, Cannabis sativa | https://www.ncbi.nlm.nih.gov/sra/?term=SRR37629892 | 129.06 GB | 4,076,928 | 93 (◆) | 9-bit / nonet |
| PBSIM3 | PacBio HiFi, simulated, Homo sapiens | PBSIM3 | 241.55 GB | 13,081,095 | 15 (■) | 8-bit / byte |
| SRR37629645 | PacBio HiFi, Sequel II, Humulus lupulus | https://www.ncbi.nlm.nih.gov/sra/?term=SRR37629645 | 267.37 GB | 6,916,124 | 93 (◆) | 9-bit / nonet |
| SRR37662767 | Oxford Nanopore, PromethION, Homo sapiens | https://www.ncbi.nlm.nih.gov/sra/?term=SRR37662767 | 301.67 GB | 14,008,312 | 90 (◆) | 9-bit / nonet |
| SRR36475960 | PacBio HiFi, Revio, Acrocomia aculeata | https://www.ncbi.nlm.nih.gov/sra/?term=SRR36475960 | 471.29 GB | 13,724,355 | 7 (■) | 8-bit / byte |

**Supplementary Table 2. Version number and configurations used for each tool**

| Tool name | Version | Configurations |
|---|---|---|
| minimap2 | 2.31-r1302 | Illumina: -a -x sr -t 16<br>PacBio HiFi: -a -x map-hifi -t 16<br>ONT: -a -x map-ont -t 16 |
| pigz | 2.8 | Compression: -9 -k -p 16 -c<br>Decompression: -d -k -p 16 -c |
| XZ | 5.8.2 | Compression: -9 -k -T 16 -c<br>Decompression: -d -k -T 16 -c |
| RENANO | v1.0 | Compression: -t 16 |
| | | Decompression: -d -t 16 |
| SPRING | 1.1.1 | FASTQ-Compression: -c -l -t 16<br>FASTR-Compression: -c -t 16 -l --fasta-input<br>Decompression: -d -t 16 -l |
| LIBBSC | 3.3.12 | Block Size: 64 MB<br>Algorithm: BWT (-m0)<br>Coder: Static (-e0)<br>LZP Preprocessing: Disabled (-p) |
| GENOZIP | 15.0.87 | FASTQ-Compression: --no-cache --threads 16 --no-test --force --reference<br>FASTR-Compression: --no-cache --threads 16 --no-test --force<br>FASTQ-Decompression: --no-cache --threads 16 --force --reference<br>FASTR-Decompression: --no-cache --threads 16 --force |

**Supplementary Table 3. Output file size (GB) when coupling FASTQ.** Bold green = smallest per row; red = largest. The datasets are annotated based on their quality score alphabet size: &#xFFFD; dataset has up to 4 quality scores; ■ up to 63 quality scores; ◆ up to 94 quality scores. FASTR-M3 size includes both the sequences file and the separate headers file.

| Dataset | FASTQ | naive-raw | naive-packed | FASTR-M0 | FASTR-M1 | FASTR-M2 | FASTR-M3 |
|---|---|---|---|---|---|---|---|
| �SRR37749835 | 1.119 | 0.998 | 0.701 | 0.885 | 0.352 | **0.256** | 0.352 |
| ■Mason | 2.229 | 2.319 | 1.649 | 2.129 | 1.199 | **1.099** | 1.199 |
| ■ERR13491966 | 5.981 | 5.973 | 3.739 | 5.966 | 2.990 | **2.984** | 2.990 |
| ◆SRR33464820 | 8.012 | 8.002 | 5.009 | 7.996 | 4.577 | **4.573** | 4.577 |
| �ERR15909551 | 17.290 | 14.568 | 10.899 | 12.137 | 5.949 | **3.915** | 5.949 |
| ■SRR37324004 | 44.315 | 44.245 | 27.702 | 44.205 | 22.158 | **22.128** | 22.158 |
| ◆SRR37629892 | 129.060 | 128.830 | 80.685 | 128.603 | 73.716 | **73.527** | 73.716 |
| ■PBSIM3 | 241.591 | 241.672 | 151.300 | 241.515 | 120.850 | **120.811** | 120.850 |
| ◆SRR37629645 | 267.381 | 266.973 | 167.141 | 266.592 | 152.725 | **152.405** | 152.725 |
| ◆SRR37662767 | 301.665 | 300.832 | 188.594 | 300.366 | 172.257 | **171.917** | 172.257 |
| ■SRR36475960 | 471.285 | 470.451 | 294.610 | 469.656 | 235.643 | **234.970** | 235.643 |

**Supplementary Table 4. Coupling wall clock time in seconds.** All conversions used 16 threads. Bold green = fastest per row; red = slowest. FASTQ has no conversion step and is not shown.

| Dataset | naive-raw | naive-packed | FASTR-M0 | FASTR-M1 | FASTR-M2 | FASTR-M3 |
|---|---|---|---|---|---|---|
| ⍰SRR37749835 | 2.80 | **1.47** | 2.20 | 2.04 | 2.30 | 2.57 |
| ■Mason | 5.70 | 3.77 | 3.86 | **2.65** | 2.69 | 2.96 |
| ■ERR13491966 | 12.57 | 11.19 | 13.77 | 7.98 | 11.51 | **7.23** |
| ◆SRR33464820 | 16.69 | 12.93 | 13.95 | 15.08 | 16.58 | **11.72** |
| ⍰ERR15909551 | 29.34 | **25.97** | 32.53 | 48.73 | 49.04 | 48.66 |
| ■SRR37324004 | 89.75 | **72.57** | 80.17 | 80.18 | 82.83 | 73.56 |
| ◆SRR37629892 | 278.95 | 194.98 | 223.81 | 219.83 | 212.95 | **181.56** |
| ■PBSIM3 | 460.61 | 387.53 | 459.47 | 384.60 | 361.62 | **305.93** |
| ◆SRR37629645 | 510.56 | 464.69 | 442.46 | 428.47 | **414.73** | 467.53 |
| ◆SRR37662767 | 646.70 | 546.01 | 542.63 | **501.45** | 526.65 | 535.07 |
| ■SRR36475960 | 892.72 | **712.47** | 925.38 | 759.98 | 723.84 | 774.62 |

**Supplementary Table 5. Output file size (GB) after applying coupling and gzip-compression.** FASTR-M3 size is the combined total of the pigz-compressed sequences and headers files. Bold green = smallest per row; red = largest.

| Dataset | FASTQ+gz | naive-raw | naive-packed | FASTR-M0 | FASTR-M1 | FASTR-M2 | FASTR-M3 |
|---|---:|---:|---:|---:|---:|---:|---:|
| ⍰SRR37749835 | 0.159 | 0.157 | 0.171 | 0.145 | 0.138 | 0.133 | **0.129** |
| ■Mason | 0.815 | 0.829 | 0.919 | 0.805 | 0.715 | 0.712 | **0.698** |
| ■ERR13491966 | 1.538 | 1.527 | 1.724 | 1.536 | 1.326 | 1.324 | **1.322** |
| ◆SRR33464820 | 3.518 | 3.770 | 4.229 | 3.511 | 3.479 | 3.477 | **3.473** |
| ⍰ERR15909551 | 1.950 | 1.804 | 1.962 | 1.704 | 1.548 | 1.480 | **1.376** |
| ■SRR37324004 | 19.672 | 20.939 | 23.639 | 19.636 | 18.855 | 18.836 | **18.797** |
| ◆SRR37629892 | 45.314 | 47.674 | 49.517 | 45.286 | 44.590 | 44.548 | **44.544** |
| ■PBSIM3 | 96.564 | 98.490 | 109.867 | 96.551 | 78.784 | 78.781 | **78.709** |
| ◆SRR37629645 | 109.715 | 114.358 | 117.642 | 109.675 | 106.696 | 106.598 | **106.580** |
| ◆SRR37662767 | 133.438 | 145.343 | 162.961 | **133.176** | 134.822 | 134.680 | 134.418 |
| ■SRR36475960 | 87.417 | 94.499 | 108.082 | 87.232 | 79.251 | 79.091 | **78.940** |

**Supplementary Table 6. Wall clock time (seconds) to compress with gzip.** FASTR-M3 time is the combined total for compressing both the sequences and headers files. Bold green = fastest per row; red = slowest.

| Dataset | FASTQ+gz | naive-raw | naive-packed | FASTR-M0 | FASTR-M1 | FASTR-M2 | FASTR-M3 |
|---|---:|---:|---:|---:|---:|---:|---:|
| ⍰SRR37749835 | 11.56 | 101.80 | 20.27 | 13.08 | **2.42** | 2.91 | 3.35 |
| ■Mason | 56.04 | 59.71 | 9.69 | 57.90 | **8.12** | 8.45 | 8.50 |
| ■ERR13491966 | 245.12 | 441.52 | 71.69 | 246.99 | 62.92 | 63.83 | **62.85** |
| ◆SRR33464820 | 186.00 | 63.51 | **21.57** | 195.56 | 37.64 | 35.90 | 37.28 |
| ⍰ERR15909551 | 229.68 | 445.68 | 117.04 | 198.17 | **44.03** | 57.54 | 68.56 |
| ■SRR37324004 | 1,022.51 | 293.75 | 113.25 | 1,002.66 | 102.87 | **100.84** | 108.02 |
| ◆SRR37629892 | 4,697.00 | 8,378.00 | 1,546.52 | 4,570.00 | **1,459.61** | 1,565.97 | 1,469.32 |
| ■PBSIM3 | 5,929.00 | 6,768.00 | 1,557.15 | 6,061.00 | 1,624.69 | 1,811.46 | **1,554.39** |
| ◆SRR37629645 | 8,213.00 | 12,453.00 | 2,122.84 | 8,255.00 | 1,989.60 | 1,995.56 | **1,975.73** |
| ◆SRR37662767 | 4,906.00 | 1,909.73 | **781.14** | 5,113.00 | 1,304.97 | 1,299.64 | 1,312.68 |
| ■SRR36475960 | 13,950.00 | 42,537.00 | 9,064.00 | 13,857.00 | 8,114.00 | **7,967.00** | 8,027.81 |

**Supplementary Table 7. Output file size (GB) after decompressing each gzipped format.** Bold green = smallest per row; red = largest.

| Dataset | FASTQ | naive-raw | naive-packed | FASTR-M0 | FASTR-M1 | FASTR-M2 | FASTR-M3 |
|---|---:|---:|---:|---:|---:|---:|---:|
| ⍰SRR37749835 | 1.119 | 0.998 | 0.701 | 0.885 | 0.352 | **0.256** | 0.352 |
| ■Mason | 2.229 | 2.319 | 1.649 | 2.129 | 1.199 | **1.099** | 1.199 |
| ■ERR13491966 | 5.981 | 5.973 | 3.739 | 5.966 | 2.990 | **2.984** | 2.990 |
| ◆SRR33464820 | 8.012 | 8.002 | 5.009 | 7.996 | 4.577 | **4.573** | 4.577 |
| ⍰ERR15909551 | 17.290 | 14.568 | 10.899 | 12.137 | 5.949 | **3.915** | 5.949 |
| ■SRR37324004 | 44.315 | 44.245 | 27.702 | 44.205 | 22.158 | **22.128** | 22.158 |
| ◆SRR37629892 | 129.060 | 128.830 | 80.685 | 128.603 | 73.716 | **73.527** | 73.716 |
| ■PBSIM3 | 241.591 | 241.672 | 151.300 | 241.515 | 120.850 | **120.811** | 120.850 |
| ◆SRR37629645 | 267.381 | 266.973 | 167.141 | 266.592 | 152.725 | **152.405** | 152.725 |
| ◆SRR37662767 | 301.665 | 300.832 | 188.594 | 300.366 | 172.257 | **171.917** | 172.257 |
| ■SRR36475960 | 471.285 | 470.451 | 294.610 | 469.656 | 235.643 | **234.970** | 235.643 |

**Supplementary Table 8. Wall clock time in seconds to decompress each gzipped format with pigz.** Bold green = fastest per row; red = slowest.

| Dataset | FASTQ | naive-raw | naive-packed | FASTR-M0 | FASTR-M1 | FASTR-M2 | FASTR-M3 |
|---|---|---|---|---|---|---|---|
| �SRR37749835 | 3.70 | 4.11 | 2.33 | 2.90 | 1.59 | **1.40** | 1.69 |
| ■Mason human | 9.39 | 10.76 | 8.91 | 8.65 | 6.86 | **6.83** | 6.94 |
| ■ERR13491966 | 19.76 | 21.48 | 18.15 | 21.73 | 15.82 | **15.14** | 15.56 |
| ◆SRR33464820 | 37.69 | 44.83 | 29.17 | 38.50 | 27.99 | **26.75** | 26.87 |
| �ERR15909551 | 56.26 | 50.94 | 38.30 | 42.04 | 20.66 | **16.58** | 27.77 |
| ■SRR37324004 | 217.57 | 201.63 | 157.05 | 209.13 | **124.10** | 126.26 | 129.60 |
| ◆SRR37629892 | 515.22 | 577.94 | 453.98 | 527.60 | 382.22 | **380.84** | 393.86 |
| ■PBSIM3 60x | 1,015.12 | 1,105.61 | 859.23 | 1,056.24 | 645.27 | 756.94 | **618.31** |
| ◆SRR37629645 | 1,086.81 | 1,273.05 | 937.49 | 1,133.29 | **877.30** | 910.11 | 923.43 |
| ◆SRR37662767 | 1,430.76 | 1,571.56 | 1,112.64 | 1,436.89 | 960.30 | 1,021.06 | **949.13** |
| ■SRR36475960 | 1,511.40 | 2,082.52 | 1,448.06 | 1,642.49 | 964.36 | **939.08** | 968.76 |

**Supplementary Table 9. Full round-trip wall clock time in seconds for performing FASTQ → coupling → gzip → gunzip → decoupling → FASTQ.** All steps used 16 threads. Bold green = fastest per row; red = slowest.

| Dataset | FASTQ | naive-raw | naive-packed | FASTR-M0 | FASTR-M1 | FASTR-M2 | FASTR-M3 |
|---|---|---|---|---|---|---|---|
| �SRR37749835 | 15.26 | 110.12 | 25.80 | 21.09 | **7.73** | 7.81 | 9.46 |
| ■Mason | 65.43 | 80.93 | 27.48 | 75.11 | 28.73 | **25.57** | 28.71 |
| ■ERR13491966 | 264.88 | 510.52 | 111.87 | 303.07 | 97.63 | 99.44 | **96.54** |
| ◆SRR33464820 | 223.69 | 139.80 | **82.07** | 257.24 | 96.05 | 97.99 | 92.22 |
| ⍰ERR15909551 | 285.94 | 562.78 | 219.84 | 306.27 | **138.33** | 147.60 | 176.63 |
| ■SRR37324004 | 1,240.08 | 680.31 | 379.26 | 1,297.07 | **371.45** | 372.35 | 384.18 |
| ◆SRR37629892 | 5,212.22 | 9,360.27 | 2,405.95 | 5,473.24 | **2,121.73** | 2,186.52 | 2,140.34 |
| ■PBSIM3 | 6,944.12 | 9,638.38 | **3,857.94** | 8,564.95 | 4,056.69 | 4,440.26 | 4,241.72 |
| ◆SRR37629645 | 9,299.81 | 14,663.62 | 4,954.89 | 10,473.38 | **4,691.85** | 4,833.81 | 4,826.96 |
| ◆SRR37662767 | 6,336.76 | 4,991.02 | **2,953.36** | 7,635.15 | 3,282.73 | 3,366.73 | 3,277.35 |
| ■SRR36475960 | 15,461.40 | 46,069.95 | 11,611.56 | 17,159.29 | 10,444.87 | **10,373.65** | 10,530.68 |

**Supplementary Table 10. Raw benchmark values for SAM, BAM, and CRAM across three representative datasets.** Wall clock times (seconds) and output sizes (MB) for compression and decompression. Bold green = fastest time or smallest size per dataset group; red = slowest or largest.

| Dataset | Format | Comp. time (s) | Comp. size (MB) | Decomp. time (s) | Decomp. size (MB) |
|---|---|---|---|---|---|
| ⍰ERR15909551 | Decoupled BAM | 145.74 | 1,686.7 | 346.32 | 11,923.5 |
| | Coupled BAM | **60.23** | **1,326.3** | 117.31 | **3,171.5** |
| | Decoupled SAM | 107.35 | 12,498.1 | 319.40 | 11,923.5 |
| | Coupled SAM | 69.35 | 3,922.9 | **93.06** | **3,171.5** |
| | CRAM | 271,070 | 1,361.8 | 146.27 | 11,923.5 |
| ■ERR13491966 | Decoupled BAM | 55.70 | 1,578.0 | 69.74 | 5,965.5 |
| | Coupled BAM | 25.58 | 1,345.4 | 40.20 | **2,982.3** |
| | Decoupled SAM | 34.22 | 5,967.2 | 35.35 | 5,965.5 |
| | Coupled SAM | **15.65** | 2,984.5 | **17.97** | **2,982.3** |
| | CRAM | 2,602.70 | **558.2** | 29.66 | 5,965.5 |
| ◆SRR33464820 | Decoupled BAM | 62.20 | 3,536.0 | 95.14 | 7,991.6 |
| | Coupled BAM | 35.04 | 3,482.2 | 63.30 | **4,566.0** |
| | Decoupled SAM | 34.45 | 7,993.9 | 47.39 | 7,991.6 |
| | Coupled SAM | **19.64** | 4,569.0 | **25.37** | **4,566.0** |
| | CRAM | 19,242 | **2,074.1** | 47.74 | 7,991.6 |

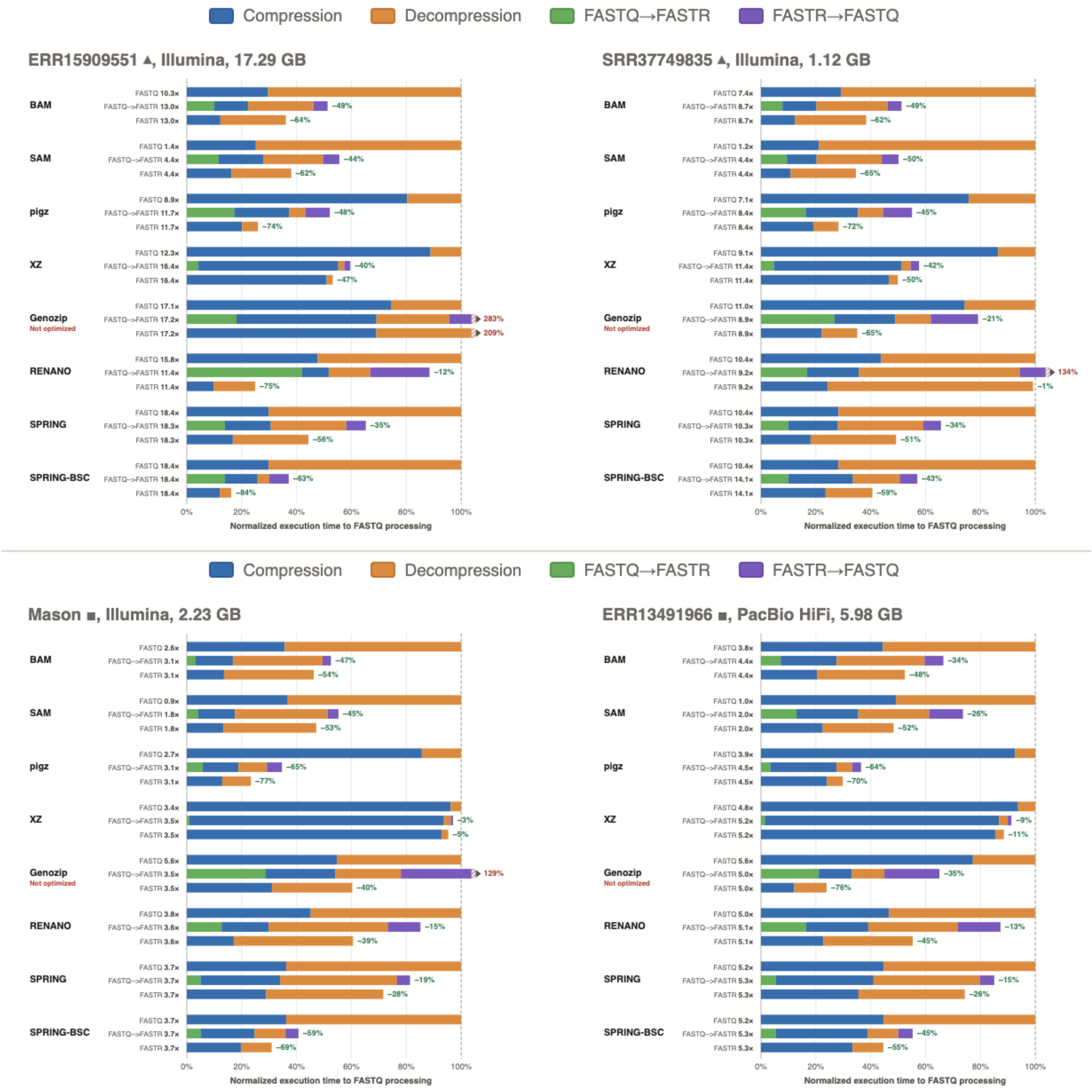

**Supplementary Figure 1. Execution time of each tool normalized to the total time of compression and decompression of FASTQ using the same tool, using ERR15909551⍰, SRR37749835⍰, Mason■, ERR13491966■ datasets.** For every tool, three configurations are shown: FASTQ (baseline), FASTQ→FASTR (full round trip including conversion from FASTQ to FASTR and back from FASTR to FASTQ), and FASTR (native, no conversion). Compression ratios are annotated per configuration. Bars exceeding 105% are truncated with their true value indicated.

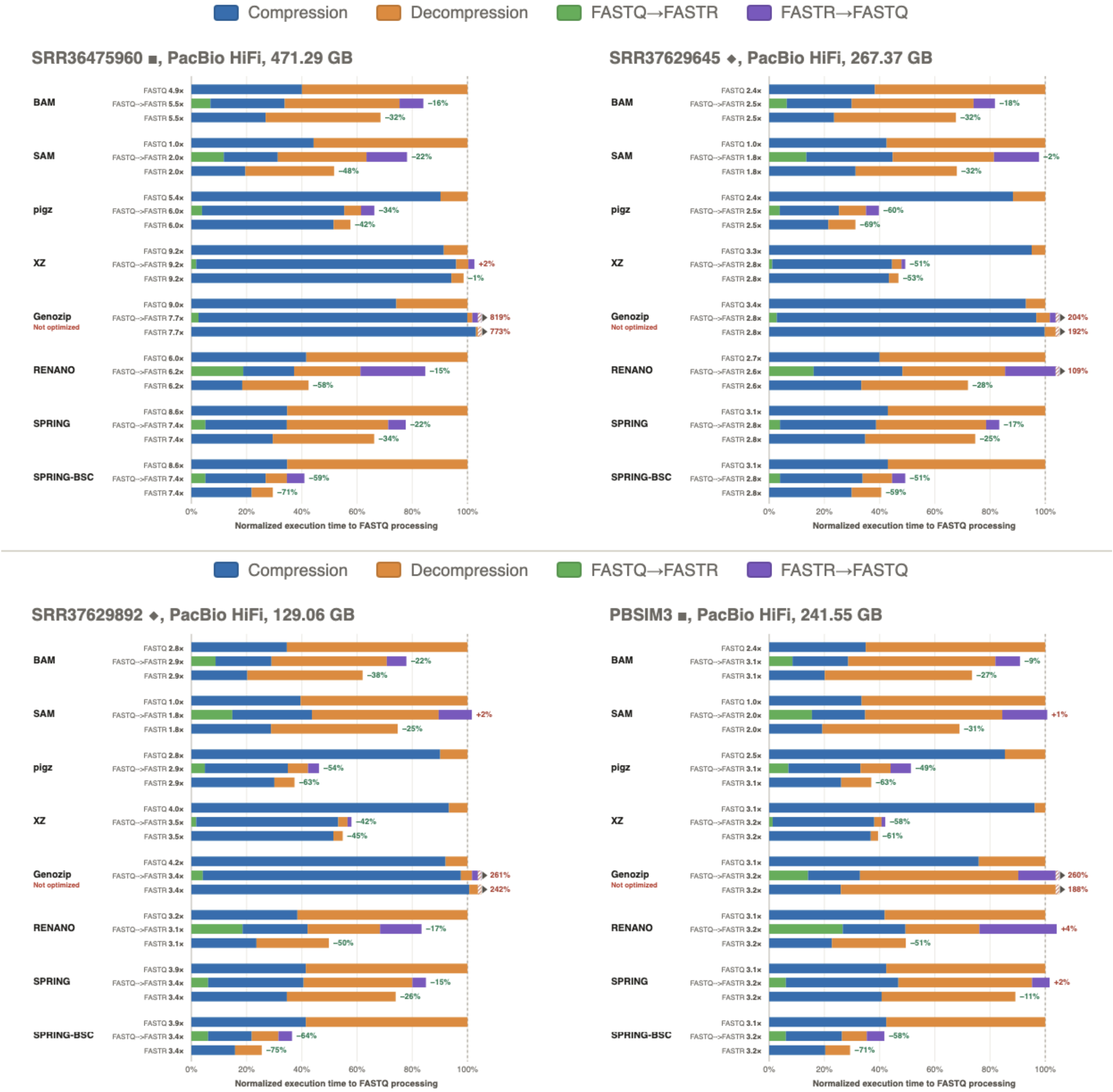

**Supplementary Figure 2. Execution time of each tool normalized to the total time of compression and decompression of FASTQ using the same tool, using SRR36475960■, SRR37629645◆, SRR37629892◆, PBSIM3■ datasets.** For every tool, three configurations are shown: FASTQ (baseline), FASTQ→FASTR (full round trip including conversion from FASTQ to FASTR and back from FASTR to FASTQ), and FASTR (native, no conversion). Compression ratios are annotated per configuration. Bars exceeding 105% are truncated with their true value indicated.

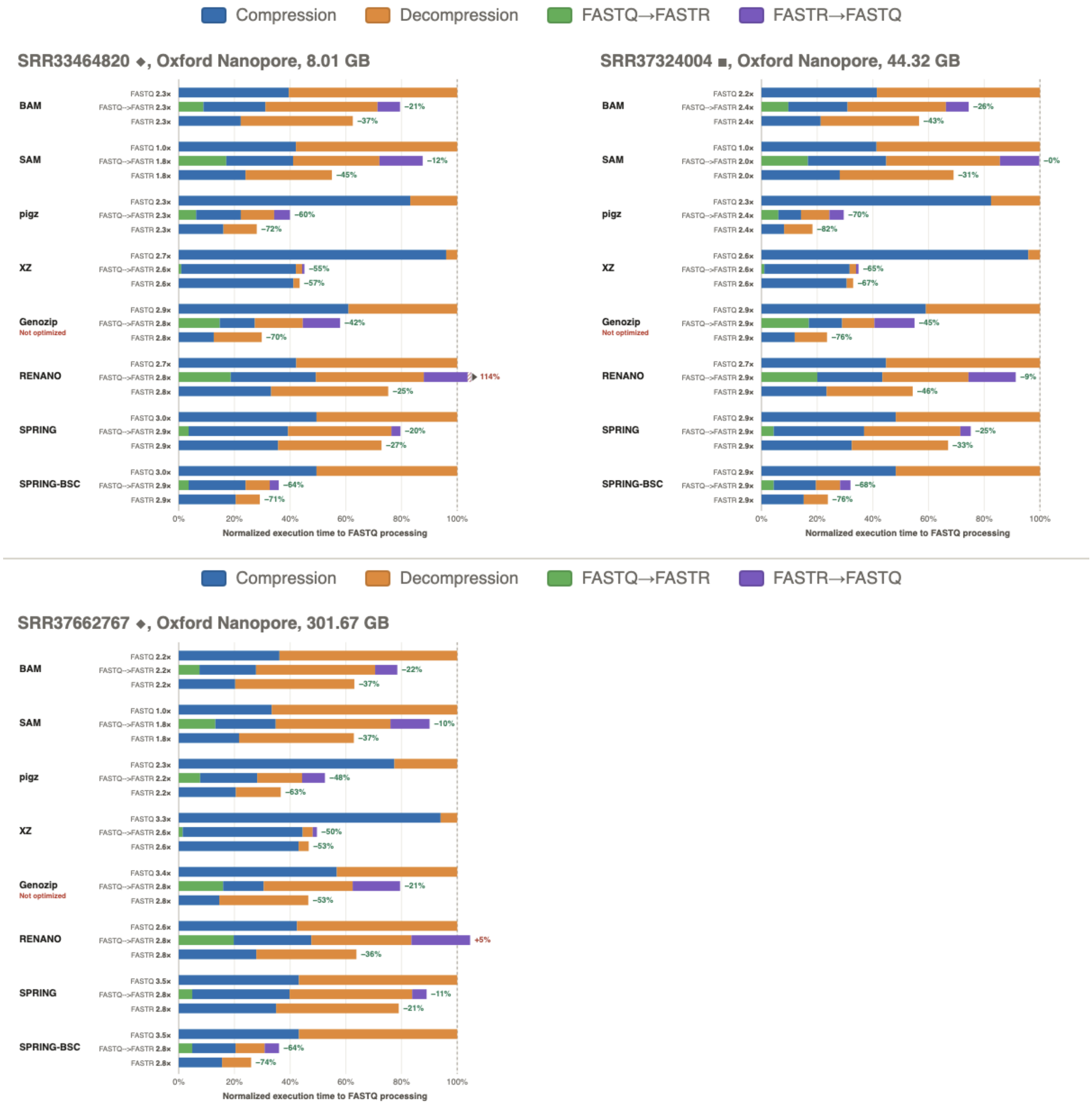

**Supplementary Figure 3. Execution time of each tool normalized to the total time of compression and decompression of FASTQ using the same tool, using SRR33464820◆, SRR37324004■, SRR37662767◆ datasets.** For every tool, three configurations are shown: FASTQ (baseline), FASTQ→FASTR (full round trip including conversion from FASTQ to FASTR and back from FASTR to FASTQ), and FASTR (native, no conversion). Compression ratios are annotated per configuration. Bars exceeding 105% are truncated with their true value indicated.

**Supplementary Table 12. Execution time, read counts, and SAM output for minimap2 on original FASTQ versus FASTR-M2 coupled data.** FASTR-M2 produces smaller SAM output by storing redundant read identifier information such as accession numbers once in the file header rather than repeating it across every read record.

| Dataset | Run | Wall (s) | Primary alignments | Unmapped reads | SAM (bytes) |
|---|---|---:|---:|---:|---:|
| ERR15909551 ⍰ | original | 17,082 | 38,742,578 | 5,459,698 | 18,524,416,751 |
| | FASTR-M2 | 16,844 | 38,742,578 | 5,459,698 | 17,904,901,114 |
| SRR37629892 ■ | original | 634 | 36,379 | 4,040,549 | 128,800,500,311 |
| | FASTR-M2 | 591 | 36,379 | 4,040,549 | 128,750,916,962 |
| SRR37324004 ◆ | original | 8,012 | 1,200,862 | 3,430 | 48,928,550,018 |
| | FASTR-M2 | 7,890 | 1,200,862 | 3,430 | 48,907,059,450 |

**Supplementary Table 13. Per-sample cloud storage and analysis costs for nibble-type compressed and uncompressed FASTQ reads on AWS S3 and AWS Healthomics.** Bold values indicate the minimum positive cost in each column.

| Format / Tier | Size (stored) | Storage /mo | Egress | Region | Compression | Decompression | Compute | Total |
|---|:---:|:---:|:---:|:---:|:---:|:---:|:---:|:---:|
| FASTQ S3 Standard | 50.00 GB | $1.150 | $4.500 | $0.5000 | $0 | $0 | **$1.1027** | $7.2527 |
| FASTQ + gzip S3 Standard | 6.36 GB | $0.1460 | $0.5730 | $0.0640 | $0.1003 | $0.0279 | **$1.1027** | $2.0139 |
| SPRING-BSC S3 Standard | **3.13 GB** | **$0.0720 ($0.0031 deep archive)** | **$0.2810** | **$0.0310** | **$0.0329** | **$0.0199** | **$1.1027** | **$1.5395** |
| HealthOmics | 21.66 Gbases | $0.1250 ($0.0251 archived) | $0.5730 | $0.0640 | $0.1003 | $0.0279 | $1.4886 | $2.3788 |

**Supplementary Table 14. Per-sample cloud storage and analysis costs for byte-type compressed and uncompressed FASTQ reads on AWS S3 and AWS Healthomics.** Bold values indicate the minimum positive cost in each column.

| Format / Tier | Size (stored) | Storage /mo | Egress | Region | Compression | Decompression | Compute | Total |
|---|---|---|---|---|---|---|---|---|
| FASTQ<br>S3 Standard | 50.00 GB | $1.150 | $4.500 | $0.5000 | $0 | $0 | **$1.1027** | $7.2527 |
| FASTQ + gzip<br>S3 Standard | 16.52 GB | $0.3800 | $1.487 | $0.1650 | $0.2437 | $0.0337 | **$1.1027** | $3.4121 |
| SPRING-BSC<br>S3 Standard | **12.53 GB** | $0.2880<br>**($0.0120 deep archive)** | **$1.128** | **$0.1250** | **$0.0578** | **$0.0240** | **$1.1027** | **$2.7255** |
| HealthOmics | 24.97 Gbases | **$0.1441**<br>($0.0290 archived) | $1.487 | $0.1650 | $0.2437 | $0.0337 | $1.4886 | $3.5621 |

**Supplementary Table 15. Per-sample cloud storage and analysis costs for nonet-type compressed and uncompressed FASTQ reads on AWS S3 and AWS Healthomics.** Bold values indicate the minimum positive cost in each column.

| Format / Tier | Size (stored) | Storage /mo | Egress | Region | Compression | Decompression | Compute | Total |
|---|---|---|---|---|---|---|---|---|
| FASTQ<br>S3 Standard | 50.00 GB | $1.150 | $4.500 | $0.5000 | $0 | $0 | **$1.1027** | $7.2527 |
| FASTQ + gzip<br>S3 Standard | 20.54 GB | $0.4720 | $1.848 | $0.2050 | $0.2265 | $0.0372 | **$1.1027** | $3.8914 |
| SPRING-BSC<br>S3 Standard | **16.96 GB** | $0.3900<br>**($0.0170 deep archive)** | **$1.527** | **$0.1700** | **$0.0648** | **$0.0308** | **$1.1027** | $3.2853 |
| HealthOmics | 24.93 Gbases | **$0.1439**<br>($0.0289 archived) | $1.848 | $0.2050 | $0.2265 | $0.0372 | $1.4886 | $3.9492 |

**Supplementary Table 16. Annual cloud storage and analysis costs for the Broad Institute sequencing fleet.** Fleet-scale projections for 146,365 samples/year (95,265 nibble, 46,720 byte, 4,380 nonet; 3,261 Tbases total). Storage costs annualized; egress, compression, decompression, and compute reflect one pipeline run per sample per year.

| Format / Tier | Size (stored) | Storage /yr | Egress | Region | Compression | Decompression | Compute /yr | Total |
| --- | --- | --- | --- | --- | --- | --- | --- | --- |
| FASTQ (raw)<br>S3 Standard | 7,318 TB | $1.85M | $658.60K | $73.20K | $0 | $0 | **$161K** | $2.74M |
| FASTQ + gzip<br>S3 Standard | 1,468 TB | $376.50K | $132.10K | $14.70K | $21.9K | $4.4K | **$161K** | $711K |
| SPRING-BSC<br>S3 Standard | **958 TB** | $247.90K<br>**($11.2K deep archive)** | **$86.20K** | **$9.60K** | **$6.12K** | **$3.15K** | **$161K** | **$514K** |
| HealthOmics | 3,261 Tbases | **$231.20K**<br>($46.2K archived) | $132.10K | $14.70K | $21.9K | $4.39K | $218K | $622K |